\documentclass[%
superscriptaddress,
 citeautoscript,
twocolumn,
 amsmath,
 amssymb,
 longbibliography,
pre,
floatfix,
]{revtex4-2}
\usepackage[utf8]{inputenc}
\usepackage{amsmath}
\usepackage{amsthm}
\usepackage{amsfonts}
\usepackage{amssymb}
\usepackage{graphicx}
\usepackage{numprint}
\usepackage{mathtools}
\usepackage{svg}
\usepackage[colorlinks=true,linkcolor=blue,citecolor=blue,urlcolor=black,bookmarks,breaklinks=true]{hyperref}
\usepackage{enumitem}
\usepackage{graphicx}% Include figure files
\usepackage{dcolumn}% Align table columns on decimal point
\usepackage{bm}% bold math
\usepackage{xcolor}
\usepackage[caption=false]{subfig}
\usepackage{comment}

\begin{document}

\title{Graph-Spectral Hyperuniformity of Binary Fields: A Diffusion Spreadability Approach}

\author{Haina Wang}
\affiliation{Department of Physics and Astronomy, University of Pennsylvania, Philadelphia, Pennsylvania, USA}
\author{Salvatore Torquato}
\affiliation{Department of Chemistry, Department of Physics, Princeton Materials Institute, Program in Applied and Computational 
Mathematics, Princeton University, Princeton, New Jersey, USA}

\begin{abstract}
Concentration imbalances across topological bottlenecks in a network can persist for long times because diffusive transport must pass through a small number of edges.
To quantitatively study how such slow, large-scale fluctuations can be suppressed, we introduce the formalism of \emph{graph-spectral hyperuniformity} for binary node signals (initial occupation fields) on connected undirected graphs via the diffusion spreadability, which directly extends hyperuniformity theory to networks with nontrivial or no spatial embedding.
Projecting node signals onto the eigenbasis of the combinatorial graph Laplacian yields an exact discrete analogue of the continuum spreadability--structure relation: on graphs with a finite spectral dimension $d_s$, suppressing the graph Fourier power spectrum as $P(\lambda) \sim \lambda^{\alpha/2}$ ($\alpha > 0$) accelerates pre-asymptotic relaxation from $t^{-d_s/2}$ to $t^{-(d_s+\alpha)/2}$.
We derive two exact direct-space interpretations: (1)~in heat-kernel diffusive windows, the concentration variance of hyperuniform node signals decays faster than the inverse effective window volume, and (2)~the time-integrated excess spreadability $\tau_S$ is proportional to the statistical energy distance between occupied and unoccupied nodes in effective-resistance space, and directly measures the Joule power dissipated by a neutral binary current distribution on the corresponding resistor network.
Using a periodic square lattice as a continuum benchmark and applying simulated-annealing spectral optimization to a Poisson-induced Delaunay triangulation, Sierpi\'nski gaskets, and a critical Erd\H{o}s--R\'enyi cluster, we verify continuum recovery, confirm $t^{-(d_s+\alpha)/2}$ pre-asymptotic relaxation, demonstrate that graph-spectral hyperuniformity is distinct from Euclidean hyperuniformity, and show that hyperuniform node placement substantially reduces $\tau_S$ and resistive dissipation without altering the network topology, especially when $d_s < 2$.
Our framework establishes graph-spectral hyperuniformity as a principled strategy for controlling transport and suppressing large-scale imbalances on fixed networks via signal placement, with potential applications in diffusive load balancing, power-grid resource siting, and damage control.
\end{abstract}

\maketitle

\section{Introduction}

The concept of diffusion spreadability~\cite{torquatoDiffusionSpreadabilityProbe2021} provides a quantitative connection between the organization of heterogeneous media and their time-dependent transport properties. 
For a two-phase medium in which a diffusing species is initially confined to one phase, spreadability measures the time evolution of the fraction transferred into the other phase. 
Torquato established exact relations between this observable and the autocovariance or spectral density of the phase arrangement for equal phase diffusivities~\cite{torquatoDiffusionSpreadabilityProbe2021}. 
These relations show how diffusion probes structure across length scales: the late-time excess spreadability is particularly sensitive to long-wavelength fluctuations, linking its decay to hyperuniformity~\cite{torquatoLocalDensityFluctuations2003,zacharyHyperuniformityTwoPhaseMedia2009,torquatoHyperuniformStatesMatter2018} and other forms of large-scale order.

Subsequent studies developed this connection into a computational and structural characterization framework. 
Wang and Torquato examined hyperuniform and nonhyperuniform media and devised a procedure for extracting large-scale structural information from diffusion data~\cite{wangDynamicMeasureHyperuniformity2022}. 
Skolnick and Torquato developed efficient random-walk simulations directly on digitized microstructures, obtaining local concentration fields and extending the numerical treatment to unequal phase diffusivities~\cite{skolnickSimulatedDiffusionSpreadability2023}. 
More recently, Yuan and Torquato improved the determination of long-wavelength structural exponents by incorporating higher-order corrections to the long-time asymptotics and developed approximations connecting short- and long-time behavior~\cite{yuanPreciseDeterminationLongTime2026}. 
These advances establish spreadability as both a transport observable and a means of identifying the structural features that govern relaxation.

Extending this perspective to networks is important because connectivity can impose transport limitations that are poorly characterized by spatial separation alone~\cite{barratDynamicalProcessesComplex2008,newmanNetworks2018}. In a connected pore system or an assembly of exchanging compartments, material must follow the available pathways. Regions separated by a small number of connections can exchange material slowly even when they are close in physical space. Pore-network descriptions of diffusion illustrate how connectivity and local transport properties jointly determine macroscopic behavior~\cite{bluntFlowPorousMedia2001}. Such restrictions matter whenever a process requires redistribution within a finite time: persistent concentration differences determine how long a system must evolve before a prescribed degree of uniformity is reached. Understanding how an initial concentration pattern interacts with these restrictions is therefore a question about achievable transport performance.

A particularly useful setting arises when the exchange network is fixed but the initial loading can be chosen. Consider equal-capacity compartments joined by symmetric exchange links, with a prescribed number of compartments initially containing solute. Every admissible loading pattern has the same total material, yet different patterns can create very different imbalances between weakly connected regions. Concentrating the load in one region may strongly excite a slow exchange mode, whereas distributing it appropriately among regions can reduce that mode's contribution. 
Source placement therefore provides a way to influence equilibration without changing the connections, exchange rates, or material budget, complementing network consensus and diffusive load-balancing strategies~\cite{olfati-saberConsensusCooperationNetworked2007}. 
Relevant objectives include reducing the concentration imbalance remaining at a specified time or shortening the time required to reach a chosen uniformity within some given tolerance.

Graph diffusion provides an established description of such exchange processes~\cite{masudaRandomWalksDiffusion2017}. 
The graph Laplacian~\cite{fiedlerAlgebraicConnectivityGraphs1973,chungSpectralGraphTheory1997}, 
\begin{equation}
L = D - A,
\end{equation}
where $D$ is the diagonal matrix of the node degrees and $A$ is the adjacency matrix, determines the available relaxation modes and their decay rates, while the initial loading pattern determines how strongly each mode is excited. 
Spreadability defined for graph diffusion, therefore, describes the dependence of the evolution of node concentrations on the initial loading field. 
It supplies a physically interpretable objective for comparing and designing source arrangements.

This dependence on mode excitation also motivates a fundamental question about hyperuniformity. 
For media embedded in a Euclidean continuum, suppression of long-wavelength fluctuations reduces the weight assigned to slowly relaxing diffusion modes~\cite{torquatoHyperuniformStatesMatter2018,torquatoDiffusionSpreadabilityProbe2021}. 
On a general graph, Laplacian eigenmodes provide an intrinsic spectral representation of a node field~\cite{shumanEmergingFieldSignal2013,ortegaGraphSignalProcessing2018}, allowing an analogous suppression to be investigated without requiring a Euclidean embedding. 
The question is whether binary occupation patterns can suppress their weight in the slow part of the spectrum, relative to random occupation at the same density, and thereby organize their relaxation in a predictable manner. 
A useful answer would connect hyperuniformity to the dynamical constraints imposed by network connectivity. 
Recent work relating hyperuniformity, structural signatures, and diffusion in geometric and disordered networks provides additional context for this direction~\cite{florescuDesignerDisorderedMaterials2009,torquato2018multifunctionality,newbyStructuralPropertiesHyperuniform2024,newbyPointPatternsNetworks2025,maherCharacterizingHyperuniformityDisordered2025,wangEncodingHyperuniformityGeometric2026, Wang2026, wangEffectiveGraphResistance2026}.

Related questions concerning the control of node signals on slow graph-spectral modes have arisen in several distinct fields, including graph signal processing, probability theory, and network science.
Notably, in graph signal processing, a sampling technique known as blue-noise sampling extracts a representative subset of nodes to reconstruct bandlimited graph signals by maximizing shortest-path distances between sampled nodes, yielding subsets whose graph Fourier power spectra are dominated by high frequencies~\cite{parada2019blue}.
Recent mathematical work has also defined spectral hyperuniformity for automorphism-invariant point processes on infinite regular trees via spherical harmonic analysis of the tree's adjacency spectrum~\cite{bylehn2025hyperuniformity}.
However, these investigations do not connect low-frequency suppression to physical transport processes on general networks, such as diffusion and resistive power dissipation.
Conversely, dynamical community-detection frameworks such as Markov Stability use graph diffusion to find partitions that \emph{maximize} persistence in slow Laplacian modes, trapping flow within weakly coupled modules~\cite{lambiotte2015random}; In a sense, this is the dynamical dual of the slow-mode suppression pursued here through hyperuniformity.

In the present work, we establish a diffusion-spreadability framework for characterizing and constructing spectrally hyperuniform binary node signals on connected undirected graphs governed by the graph Laplacian, which we term \emph{graph-spectral hyperuniform signals}.
By expressing the normalized excess spreadability in the Laplacian eigenbasis, we obtain an exact discrete analogue of the continuum spreadability--structure relation: suppressing the normalized graph Fourier power spectrum as $P(\lambda) \sim \lambda^{\alpha/2}$ ($\alpha > 0$) as $\lambda \to 0$ accelerates pre-asymptotic relaxation from the uncorrelated baseline $t^{-d_s/2}$ to $t^{-(d_s+\alpha)/2}$, where $d_s$ is the intrinsic spectral dimension of the host graph~\cite{burioniRandomWalksGraphs2005}.
Alongside this spectral definition, we derive two exact direct-space interpretations.
First, heat-kernel diffusion defines topology-adapted effective observation windows, and hyperuniform signals suppress concentration variance across nodes faster than the inverse window volume. 
Second, the time-integrated excess spreadability $\tau_S$ is proportional to the statistical energy distance~\cite{szekelyEnergyStatisticsClass2013} between occupied and unoccupied nodes in effective-resistance space~\cite{doyleRandomWalksElectric1984,kleinResistanceDistance1993}.
Using a fixed-density simulated-annealing spectral optimization procedure~\cite{yeongReconstructingRandomMedia1998} across four canonical graph families---a two-dimensional periodic square lattice, a Poisson-induced Delaunay triangulation, two sizes of the Sierpi\'nski gasket, and a critical Erd\H{o}s--R\'enyi percolation cluster---we verify exact continuum recovery, confirm that relaxation is governed universally by $d_s$ rather than any embedding dimension, demonstrate that graph-spectral hyperuniformity is fundamentally distinct from Euclidean hyperuniformity, and show via $\tau_S$ and resistance-space pair correlations how hyperuniform node placement drastically accelerates global equilibration without modifying the underlying network topology.

\begin{figure*}[t]
    \centering
    \includegraphics[width=0.7\textwidth]{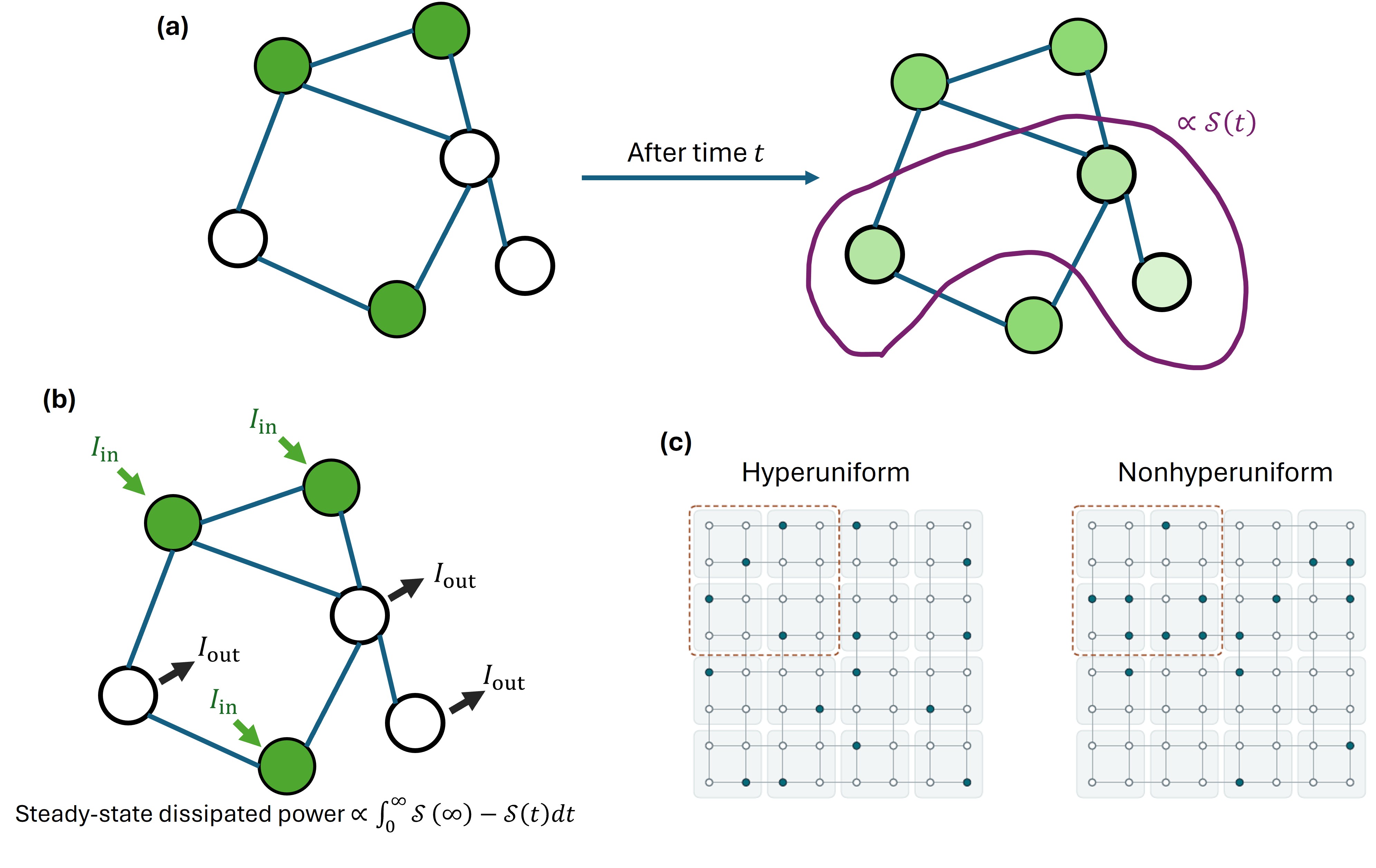}
    \caption{Schematic of the diffusion-spreadability framework and graph-spectral hyperuniformity.
(a)~Initially occupied nodes (green) diffuse into unoccupied nodes (white).
Here, $\mathcal{S}(t)$ measures the fraction of initial solute transferred into the initially unoccupied subset (outlined) at time $t$.
(b)~Currents $I_{\mathrm{in}}$ are injected at occupied nodes and $I_{\mathrm{out}}$ are extracted at unoccupied nodes dissipate.
At steady state, the Joule power is proportional to the integrated excess spreadability.
(c)~Hyperuniform (left) versus nonhyperuniform (right) binary node signals on an $8 \times 8$ periodic square lattice with quarter occupation ratio (wraparound edges omitted). 
Choosing one occupied node per shaded $2 \times 2$ cell restricts occupation number fluctuations in the observation window to the window boundary, whereas random placement produces fluctuations that grow with the size of the window.}
    \label{fig:schematic}
\end{figure*}

We illustrate the basic idea behind the generalization of diffusion spreadability on nodes of graphs and its link to electric-power dissipation in the schematic of Fig. \ref{fig:schematic}.
Figure~\ref{fig:schematic}(a) depicts graph diffusion spreadability $\mathcal{S}(t)$, which measures the fraction of initially occupied solute (green) transferred into the initially unoccupied subset at time $t$ under diffusion governed by the graph Laplacian. 
Figure~\ref{fig:schematic}(b) illustrates the corresponding electrical-network interpretation: 
Injecting identical steady currents $I_{\mathrm{in}}$ at occupied nodes and extracting currents $I_{\mathrm{out}}$ at unoccupied nodes yields a total steady-state Joule power dissipation proportional to the time-integrated excess spreadability $\int_0^\infty [\mathcal{S}(\infty) - \mathcal{S}(t)]\,dt$. 
Fig.~\ref{fig:schematic}(c) contrasts hyperuniform and nonhyperuniform binary occupation on an $8 \times 8$ periodic square lattice with quarter occupancy ($\phi_2 = 1/4$). 
When one vertex is placed independently and uniformly at random inside each shaded $2 \times 2$ cell (left), every complete cell inside a large observation window contributes exactly one occupied vertex, so local count fluctuations can arise only from cells intersected by the window boundary, the defining hallmark of hyperuniformity. 
By contrast, when the same $16$ occupied vertices are distributed uniformly at random across the entire lattice (right), fluctuations accumulate throughout the interior of the window and are much more pronounced. 
For example, the outlined $4 \times 4$ window contains $4$ occupied vertices in the hyperuniform pattern versus $7$ in the random pattern. 
On a general network without a regular tiling or Euclidean embedding, our diffusion-spreadability framework generalizes this principle using the graph Laplacian's power spectrum to suppress large-scale occupation imbalances across every region and bottleneck of the host graph.

The remainder of the paper is organized as follows.
In Sec.~\ref{sec:def}, we briefly review the definitions of diffusion spreadability and hyperuniformity for two-phase media in Euclidean space.
In Sec.~\ref{sec:spectralhu}, we formulate graph-spectral spreadability and hyperuniformity, establish its scaling with the spectral dimension $d_s$ (including the limits of gapped graph families), and derive the two exact direct-space interpretations in terms of effective diffusive windows and effective resistance.
In Sec.~\ref{sec:methods}, we introduce the four combinatorial graph models and their cumulative Laplacian spectral densities and detail the simulated-annealing inverse optimization algorithm, with full algorithmic parameters and exponent-fitting protocols provided in the Appendices.
In Sec.~\ref{sec:res}, we present our numerical results: continuum recovery on the periodic square lattice, spectral optimization and the contrast with Euclidean structure factors on the periodic Delaunay network, anomalous relaxation on the Sierpi\'nski gasket and critical Erd\H{o}s--R\'enyi cluster, and a comparative analysis of $\tau_S$ and resistance-space pair correlations across topologies.
Finally, we provide conclusions and discuss potential new directions in Sec.~\ref{sec:conclusions}.

\section{Preliminaries: Diffusion Spreadability and Hyperuniformity in Euclidean Space}
\label{sec:def}
Consider a statistically homogeneous two-phase medium in $d$-dimensional Euclidean space $\mathbb{R}^d$, where a total volume $V$ is partitioned into two regions $V_1$ and $V_2$ ($V = V_1 + V_2$) with volume fractions $\phi_1 = V_1/V$ and $\phi_2 = V_2/V = 1 - \phi_1$. Suppose a solute is initially confined uniformly to phase $V_2$ at unit concentration,
\begin{equation}
c(\mathbf{r}, 0) = \begin{cases}
1, & \mathbf{r} \in V_2, \\
0, & \mathbf{r} \in V_1,
\end{cases}
\end{equation}
and subsequently diffuses across both phases with equal diffusivity $D$ and no interfacial resistance or reactions, according to the continuum diffusion equation
\begin{equation}
\frac{\partial c(\mathbf{r}, t)}{\partial t} = D \nabla^2 c(\mathbf{r}, t).
\end{equation}
The \emph{diffusion spreadability} $\mathcal{S}(t)$ is defined as the fraction of the total initial solute that has transferred into region $V_1$ at time $t$~\cite{torquatoDiffusionSpreadabilityProbe2021}:
\begin{equation}
\mathcal{S}(t) = \frac{1}{V_2} \int_{V_1} c(\mathbf{r}, t)\, d\mathbf{r}.
\end{equation}
As $t \to \infty$, the concentration equilibrates uniformly to $c(\mathbf{r}, \infty) = \phi_2$, so $\mathcal{S}(t)$ increases monotonically from $\mathcal{S}(0) = 0$ to $\mathcal{S}(\infty) = \phi_1$. Subtracting $\mathcal{S}(t)$ from its long-time limit and normalizing by $\phi_1$ yields the \textit{normalized excess spreadability} $[\mathcal{S}(\infty) - \mathcal{S}(t)]/\phi_1$, which decays from $1$ at $t = 0$ to $0$ as $t \to \infty$.

In the infinite-volume limit ($V \to \infty$), Torquato established an exact relation connecting the normalized excess spreadability to the two-point microstructure of the medium~\cite{torquatoDiffusionSpreadabilityProbe2021}:
\begin{equation}
\frac{\mathcal{S}(\infty) - \mathcal{S}(t)}{\phi_1}
= \frac{1}{(2\pi)^d} \int_{\mathbb{R}^d} \frac{\tilde{\chi}_{V_2}(\mathbf{k})}{\phi_1 \phi_2}\, e^{-D k^2 t}\, d\mathbf{k},
\label{continuum_pragertorquato}
\end{equation}
where $\mathbf{k}$ is the wave vector ($k = |\mathbf{k}|$) and $\tilde{\chi}_{V_2}(\mathbf{k})$ is the spectral density, i.e., the Fourier transform of the two-phase autocovariance function $\chi_{V_2}(\mathbf{r}) = S_2(\mathbf{r}) - \phi_2^2$, with $S_2(\mathbf{r})$ denoting the probability that two points separated by displacement $\mathbf{r}$ both lie in $V_2$. Because $\chi_{V_2}(\mathbf{0}) = \phi_1\phi_2$, the right-hand side of Eq.~\eqref{continuum_pragertorquato} evaluates to unity at $t = 0$. Remarkably, Eq.~\eqref{continuum_pragertorquato} represents one of the rare exact cases in which a time-dependent macroscopic transport property depends strictly on two-point structural correlations.

Equation~\eqref{continuum_pragertorquato} shows that the long-time decay of the excess spreadability is governed directly by the small-$k$ (long-wavelength) behavior of $\tilde{\chi}_{V_2}(\mathbf{k})$. Specifically, for a power-law spectral density in the limit $k \to 0$,
\begin{widetext}
\begin{equation}
\tilde{\chi}_{V_2}(\mathbf{k}) \sim k^{\alpha} \quad (k \to 0)
\iff
\frac{\mathcal{S}(\infty) - \mathcal{S}(t)}{\phi_1} \sim t^{-\frac{d + \alpha}{2}} \quad (t \to \infty).
\end{equation}
\end{widetext}
The exponent $\alpha$ classifies the large-scale structural order of the medium:
\begin{itemize}
    \item \emph{Anti-hyperuniform} ($-d < \alpha < 0$): Long-wavelength volume-fraction fluctuations are enhanced relative to an uncorrelated medium, slowing late-time relaxation below $t^{-d/2}$.
    \item \emph{Nonhyperuniform} ($\alpha = 0$): The spectral density approaches a positive constant as $k \to 0$ (e.g., uncorrelated random media), yielding the baseline decay $t^{-d/2}$.
    \item \emph{(Non-stealthy) hyperuniform} ($0 < \alpha < \infty$): Large-scale fluctuations are anomalously suppressed ($\tilde{\chi}_{V_2}(\mathbf{k}) \to 0$ as $k \to 0$), accelerating the late-time decay to $t^{-(d+\alpha)/2}$.
    \item \emph{Stealthy hyperuniform} ($\alpha = \infty$): The spectral density vanishes identically over a finite exclusion zone around the origin, $\tilde{\chi}_{V_2}(\mathbf{k}) = 0$ for $0 < k < K$ (which occurs in both periodic and disordered stealthy media), leading to exponentially fast relaxation at long times, $[\mathcal{S}(\infty) - \mathcal{S}(t)]/\phi_1 \sim \exp(-c t)$ (up to a possible algebraic prefactor).
\end{itemize}

\section{Graph-spectral Spreadability and Hyperuniformity}
\label{sec:spectralhu}
\subsection{Formalism of graph-spectral hyperuniformity}
We now extend the continuum spreadability framework directly to binary node signals on undirected, connected graphs. 
Consider a graph $G = (V, E)$ with $N = |V|$ nodes partitioned into two disjoint subsets $V_1$ and $V_2$, with node fractions $\phi_1 = |V_1|/N$ and $\phi_2 = |V_2|/N = 1 - \phi_1$. The initial binary concentration vector $\mathbf{c}(0) \in \{0, 1\}^N$ is the indicator vector of $V_2$:
\begin{equation}
c_i(0) = \begin{cases}
1, & i \in V_2, \\
0, & i \in V_1.
\end{cases}
\end{equation}
Throughout this work, we use the terms \emph{binary node signal} (or simply \emph{node signal}) and \emph{occupation field} interchangeably to refer to the initial binary vector $\mathbf{c}(0)$.
Assuming uniform node capacities and a unit edge diffusion constant, the concentration vector $\mathbf{c}(t)$ evolves according to the combinatorial graph Laplacian diffusion equation,
\begin{equation}
\dot{\mathbf{c}}(t) = -L\mathbf{c}(t).
\label{eq:diffusion_graph}
\end{equation}
The graph Laplacian $L$ is the natural discrete analogue of $-\nabla^2$; for example, on a two-dimensional square mesh, $L$ reproduces the standard five-point finite-difference stencil for $-\nabla^2$.

Analogous to the continuum definition, we define the graph-spectral diffusion spreadability $\mathcal{S}(t)$ as the fraction of the total initial solute that has transferred into the node subset $V_1$ at time $t$:
\begin{equation}
\mathcal{S}(t) = \frac{1}{|V_2|} \sum_{i \in V_1} c_i(t) = \frac{1}{N\phi_2}\,\mathbf{c}(t)\cdot\left[\mathbf{1} - \mathbf{c}(0)\right].
\label{eq:graph_St}
\end{equation}
Because total solute is conserved and the graph is connected, $\mathbf{c}(t)$ equilibrates to the uniform state $\phi_2\mathbf{1}$ as $t \to \infty$, so $\mathcal{S}(t)$ increases monotonically from $\mathcal{S}(0) = 0$ to $\mathcal{S}(\infty) = \phi_1$. The normalized excess spreadability $[\mathcal{S}(\infty) - \mathcal{S}(t)]/\phi_1$ therefore decays from $1$ at $t = 0$ to $0$ as $t \to \infty$. 

Because $L$ is real, symmetric, and positive semidefinite, it admits an orthonormal eigenbasis $\{\mathbf{u}_i\}_{i=1}^N$ with real eigenvalues $0 = \lambda_1 < \lambda_2 \le \dots \le \lambda_N$, where $\mathbf{u}_1 = N^{-1/2}\mathbf{1}$ is the uniform steady-state mode. 
Expanding the solution of Eq.~\eqref{eq:diffusion_graph} in this basis gives
\begin{equation}
\mathbf{c}(t) = \sum_{i=1}^{N} \left[\mathbf{u}_i \cdot \mathbf{c}(0)\right] \mathbf{u}_i\, e^{-\lambda_i t}.
\label{eq:graph_ct}
\end{equation}
Substituting Eq.~\eqref{eq:graph_ct} into Eq.~\eqref{eq:graph_St} and using $\mathbf{c}(t)\cdot\mathbf{1} = N\phi_2$ together with $\left[\mathbf{u}_1 \cdot \mathbf{c}(0)\right]^2 = N\phi_2^2$ yields the exact graph spreadability--structure relation:
\begin{equation}
\begin{split}
\frac{\mathcal{S}(\infty) - \mathcal{S}(t)}{\phi_1} &= \frac{\mathbf{c}(0)^T e^{-tL} \mathbf{c}(0) - N\phi_2^2}{N\phi_1\phi_2} \\
&= \frac{1}{N\phi_1\phi_2} \sum_{i=2}^{N} \left[\mathbf{u}_i \cdot \mathbf{c}(0)\right]^2 e^{-\lambda_i t}\\
&= \frac{1}{N} \sum_{i=2}^{N} P(\lambda_i)\, e^{-\lambda_i t},
\end{split}
\label{eq:graph_spreadability}
\end{equation}
where
\begin{equation}
P(\lambda_i) \equiv \frac{\left[\mathbf{u}_i \cdot \mathbf{c}(0)\right]^2}{\phi_1\phi_2}
\label{eq:graph_power_spectrum}
\end{equation}
is the normalized \textit{graph Fourier power spectrum} of the binary occupation field $\mathbf{c}(0)$, normalized so that a uniformly random binary signal of density $\phi_2$ (i.e., choosing $N\phi_2$ nodes at random) has exact mean 
\begin{equation}
    \mathbb{E}_\mathrm{rand}[P(\lambda_i)] =  N/(N-1) \approx 1
    \label{eq:Erand_P}
\end{equation}
 for all $i \ge 2$, which follows immediately from Parseval's identity, $\sum_{i=2}^{N} P(\lambda_i) = N$, and the exchangeability of uniformly random permutations. 
 Equation~\eqref{eq:graph_spreadability} is the discrete graph analogue of the continuum relation~\eqref{continuum_pragertorquato}, where the power spectrum $P(\lambda_i)$ plays the role of the Euclidean-space spectral density $\tilde{\chi}_{V_2}(\mathbf{k})$.
 Inserting \eqref{eq:Erand_P} into \eqref{eq:graph_spreadability} yields the expected normalized excess spreadability for random binary signals:
 \begin{equation}
     \mathbb{E}_\mathrm{rand}\left[\frac{\mathcal{S}(\infty) - \mathcal{S}(t)}{\phi_1}\right] = \frac{\operatorname{Tr}(e^{-tL}) - 1}{N - 1}.
     \label{eq:rand_spreadability}
 \end{equation}

We remark that for a binary partition under combinatorial Laplacian diffusion, the normalized excess spreadability $(\mathcal{S}(\infty) - \mathcal{S}(t))/\phi_1$ is proportional to the combinatorial Markov Stability $r_{\mathrm{comb}}(t; H) = 2\phi_1\phi_2\,[\mathcal{S}(\infty) - \mathcal{S}(t/\bar{z})]/\phi_1$ introduced for multiscale community detection \cite{lambiotte2015random}, where $\bar{z}$ is the mean degree. 
In this sense, graph-spectral hyperuniformity is the dynamical dual of modular community detection: whereas community detection maximizes Markov Stability to trap diffusive flow within weakly coupled modules (exciting the slowest Laplacian modes), hyperuniform signals suppress slow modes to accelerate equilibration.

On any finite connected graph, the Fiedler eigenvalue $\lambda_2$ is strictly positive, so $[\mathcal{S}(\infty) - \mathcal{S}(t)]/\phi_1$ necessarily crosses over to exponential decay $e^{-\lambda_it}$ beyond the finite-size diffusion time $t^* = 1/\lambda_2$, where $\lambda_i\geq \lambda_2$ is the smallest eigenvalue such that $P(\lambda_i)>0$.
Asymptotic power-law relaxation therefore requires considering an infinite graph sequence ($N \to \infty$) whose Laplacian eigenvalue density $\rho(\lambda)$ exhibits power-law scaling as $\lambda \to 0$. In $d$-dimensional Euclidean space, the continuum dispersion $\lambda = k^2$ and spherical-shell density $\rho(k) \sim k^{d-1}$ imply $\rho(\lambda) = \rho(k)\,dk/d\lambda \sim \lambda^{d/2 - 1}$. Extending this relation to general graphs defines the \emph{spectral dimension} $d_s$ through the low-eigenvalue density of states:
\begin{equation}
\rho(\lambda) \sim \lambda^{\frac{d_s}{2} - 1}, \qquad \lambda \to 0.
\label{eq:spectral_dim}
\end{equation}

Notably, in random-walk theory, $d_s$ governs the long-time decay of the node-averaged return probability $p_0$ of a continuous-time random walker evolving under $L$: in the infinite-graph limit, $p_0(t) = N^{-1}\mathrm{Tr}(e^{-tL}) = \int_0^\infty \rho(\lambda) e^{-\lambda t}\,d\lambda \sim t^{-d_s/2}$ as $t \to \infty$ \cite{burioniRandomWalksGraphs2005}.
Graphs with $d_s \le 2$ are therefore \emph{recurrent}, i.e., a random walker returns to its origin with probability $1$, whereas graphs with $d_s > 2$ are \emph{transient}, i.e., a walker has a nonzero probability of escaping to infinity.

In the infinite-graph limit, replacing the mode sum in Eq.~\eqref{eq:graph_spreadability} by an integral against $\rho(\lambda)$ shows that the long-time decay of the excess spreadability is governed jointly by $d_s$ and the low-eigenvalue scaling of $P(\lambda)$. Specifically, 
\begin{widetext}
\begin{equation}
P(\lambda) \sim \lambda^{\alpha/2} \quad (\lambda \to 0)
\iff
\frac{\mathcal{S}(\infty) - \mathcal{S}(t)}{\phi_1} \sim t^{-\frac{d_s + \alpha}{2}} \quad (t \to \infty),
\label{eq:graph_scaling}
\end{equation}
\end{widetext}
where the exponent $\alpha/2$ is chosen to match the continuum identification $\lambda \sim k^2$ (so that $\lambda^{\alpha/2} \sim k^\alpha$). 

We note that not all infinite graph sequences admit a finite spectral dimension $d_s$.
In particular, expander families, such as random $k$-regular graphs ($k \ge 3$) and many small-world networks, maintain a strictly positive spectral gap $\lambda_2 \ge \Delta > 0$ as $N \to \infty$, so $\rho(\lambda)$ vanishes identically on $(0, \Delta)$.
On these graphs, any initial occupation field $\mathbf{c}(0)$ relaxes exponentially ($\propto e^{-\Delta t}$); formally, such networks correspond to $d_s = \infty$.
Similarly, certain sparse random graphs (such as supercritical Erd\H{o}s--R\'enyi giant components) exhibit exponentially suppressed Lifshitz tails in $\rho(\lambda)$ as $\lambda \to 0$ rather than power-law scaling.
However, we note that while asymptotic power-law hyperuniformity [Eq.~\eqref{eq:graph_scaling}] applies specifically to graph families with a finite spectral dimension, the exact finite-graph spreadability relation~\eqref{eq:graph_spreadability} and the direct-space interpretations developed below remain valid on any connected graph: suppressing low-lying modes in $[\lambda_2, \Lambda)$ on a network with positive $\lambda_2$ will further accelerate the already exponential relaxation.

In direct parallel with Euclidean space, $\alpha$ classifies the large-scale graph-spectral hyperuniform order of the binary node signal:
\begin{itemize}
    \item \emph{Anti-hyperuniform} ($-d_s < \alpha < 0$): Low-eigenvalue modes are enhanced relative to random occupation, slowing relaxation below $t^{-d_s/2}$.
    \item \emph{Nonhyperuniform} ($\alpha = 0$): $P(\lambda)$ approaches a positive constant as $\lambda \to 0$ (e.g., uncorrelated random occupation), yielding the baseline decay $t^{-d_s/2}$.
    \item \emph{(Non-stealthy) hyperuniform} ($0 < \alpha < \infty$): Low-eigenvalue spectral weight vanishes as $P(\lambda) \sim \lambda^{\alpha/2}$, accelerating relaxation to $t^{-(d_s + \alpha)/2}$.
    \item \emph{Stealthy hyperuniform} ($\alpha = \infty$): $P(\lambda) = 0$ identically over a finite low-eigenvalue band $0 < \lambda < \Lambda$, yielding exponentially fast relaxation at long times.
\end{itemize}

In practice, because binary signal-generation rules are generally network-specific, we treat the scaling \eqref{eq:graph_scaling} operationally by fitting the small-$\lambda$ power spectrum, as well as the \textit{pre-asymptotic behavior} of the spreadability, of large finite graphs; see Appendix \ref{app:fitting}. 
We will also analyze finite-size effects using two sizes of the Sierpi\'nski gasket graph (see Sec. \ref{sec:models}), by verifying that the pre-asymptotic scaling window widens with $t^* = 1/\lambda_2$ as $N$ increases.

\subsection{Direct-space interpretation via effective diffusive windows}
\label{sec:dir1}
Next, we show that graph-spectral hyperuniformity admits a straightforward direct-space interpretation aligned with Euclidean-space hyperuniformity, in the sense that large-scale concentration fluctuations are strongly suppressed. Specifically, the diffusion dynamics defines an effective soft observation window whose ``volume'' is the number of nodes explored by a random walker up to a given time horizon.

Under the diffusion dynamics \eqref{eq:diffusion_graph}, the concentration at node $j$ at time $t$ is given by
\begin{equation}
c_j(t) = \sum_{k=1}^{N} K_{j, k}(t)\, c_k(0), \qquad K_t \equiv e^{-tL},
\end{equation}
where $K_{j, k}(t)$ is the symmetric heat kernel of the graph. 
Because $L$ is symmetric and $L\mathbf{1} = \mathbf{0}$, the heat kernel satisfies  $K_{j, k}(t) \ge 0$ and $\sum_{k=1}^{N} K_{j, k}(t) = \sum_{j=1}^{N} K_{j, k}(t) = 1$.
Physically, $K_{j, k}(t)$ is the probability that a continuous-time random walker starting at node $j$ occupies node $k$ at time $t$. 
In other words, the $j$-th row of $K_t$ acts as a normalized, smooth observation window centered at node $j$, and $c_j(t)$ is a weighted average of the initial binary occupation $c_k(0) \in \{0, 1\}$ over this neighborhood of node $j$.

To quantify the size of this window at node $j$, we use the inverse participation ratio, i.e., the effective support size of the probability distribution $K_{j, k}(t)$:
\begin{equation}
V_{\mathrm{eff}, j}(t) \equiv \left[\sum_{k=1}^{N} K_{j, k}(t)^2\right]^{-1} = \frac{1}{(e^{-2tL})_{jj}} = \frac{1}{K_{j, j}(2t)},
\end{equation}
where the second equality follows from the symmetry and semigroup property $K_t^2 = K_{2t}$. 
If a window were uniformly distributed over $m$ nodes ($K_t = 1/m$ on those nodes), this definition yields $V_{\mathrm{eff}, j} = m$ exactly. On a general graph, $V_{\mathrm{eff}, j}(t)$ equals the reciprocal of the random-walk return probability at time $2t$: it begins at $V_{\mathrm{eff}, j}(0) = 1$ (each node probes only itself) and grows monotonically toward $N$ as $t \to \infty$ (the window spans the entire graph).

Crucially, because a disordered graph is not translationally invariant, $V_{\mathrm{eff}, j}(t)$ depends on the local topology around the starting node $j$. At a given time horizon $t$, a walker initialized at a high-degree hub or inside a densely connected region disperses rapidly, yielding a small return probability $K_{j, j}(2t)$ and a large effective window volume $V_{\mathrm{eff}, j}(t)$. 
Conversely, a walker initialized on a dangling branch, peripheral node, or behind a topological bottleneck remains locally trapped for longer, yielding a larger $K_{j, j}(2t)$ and a smaller $V_{\mathrm{eff}, j}(t)$. 
The heat-kernel window therefore adapts automatically to the local topology of the network rather than prescribing a fixed radius in terms of e.g., shortest paths lengths.

To characterize the global spatial fluctuations across the graph, we define the variance of the node concentration field $\mathbf{c}(t)$ at time $t$:
\begin{equation}
\begin{split}
\mathrm{Var}\!\left(c(t)\right) &\equiv \frac{1}{N}\sum_{j=1}^{N} \left[c_j(t) - \phi_2\right]^2 \\
&= \frac{1}{N}\|e^{-tL} \mathbf{f}\|_2^2 = \frac{1}{N} \mathbf{f}^T e^{-2tL} \mathbf{f},
\end{split}
\end{equation}
where $\mathbf{f} = \mathbf{c}(0) - \phi_2 \mathbf{1}$ is the zero-mean occupation fluctuation vector (so that $f_i = \phi_1$ for $i \in V_2$, $f_i = -\phi_2$ for $i \in V_1$, and $\sum_i f_i = 0$). 
Comparing with the spectral representation of the normalized excess spreadability \eqref{eq:graph_spreadability} gives the exact real-space identity
\begin{equation}
\frac{\mathrm{Var}\!\left(c(t)\right)}{\phi_1 \phi_2} =   \frac{\mathcal{S}(\infty) - \mathcal{S}(2t)}{\phi_1}.
\label{Var-Spr}
\end{equation}
Thus, the excess spreadability at time $2t$ is directly proportional to the variance of local density fluctuations measured through diffusive windows of time horizon $t$.

This identity becomes especially transparent when compared against a random binary signal of fixed density $\phi_2$. 
For a single window centered at node $j$, averaging $\left[c_j(t) - \phi_2\right]^2$ over all uniformly random subsets of size $N\phi_2$ yields
\begin{equation}
\begin{split}
\mathbb{E}_\mathrm{rand}\!\left[\left(c_j(t) - \phi_2\right)^2\right] &= \frac{N}{N-1}\phi_1\phi_2 \left(K_{j, j}(2t) - \frac{1}{N}\right)\\
&= \frac{N}{N-1}\phi_1\phi_2 \left(\frac{1}{V_{\mathrm{eff}, j}(t)} - \frac{1}{N}\right).
\end{split}
\end{equation}
Averaging over all window centers $j = 1, \dots, N$ defines the global effective window volume $V_{\mathrm{eff}}(t)$ as the harmonic mean of the local volumes, or equivalently the inverse of the node-averaged return probability:
\begin{equation}
V_{\mathrm{eff}}(t) \equiv \left[\frac{1}{N}\sum_{j=1}^{N} \frac{1}{V_{\mathrm{eff}, j}(t)}\right]^{-1} = \frac{N}{\mathrm{Tr}(e^{-2tL})},
\end{equation}
which gives the exact random-field variance
\begin{equation}
\mathbb{E}_\mathrm{rand}\!\left[\mathrm{Var}\!\left(c(t)\right)\right] = \frac{N}{N-1}\phi_1\phi_2 \left(\frac{1}{V_{\mathrm{eff}}(t)} - \frac{1}{N}\right).
\end{equation}
For a graph sequence with Laplacian spectral dimension $d_s$ ($\rho(\lambda) \sim \lambda^{d_s/2 - 1}$ as $\lambda \to 0$), the trace scales in the intermediate-time regime ($1 \ll V_{\mathrm{eff}}(t) \ll N$) as $N^{-1}\mathrm{Tr}(e^{-2tL}) \sim t^{-d_s/2}$, so the effective window volume grows as a power law in time:
\begin{equation}
V_{\mathrm{eff}}(t) \sim t^{d_s/2}.
\label{eq:Veff_scaling}
\end{equation}
Consequently, for a random binary occupation field, the concentration variance decays inversely with the effective window volume,
\begin{equation}
\mathbb{E}_\mathrm{rand}\!\left[\mathrm{Var}\!\left(c(t)\right)\right] \sim \frac{1}{V_{\mathrm{eff}}(t)} \sim t^{-d_s/2}.
\end{equation}
By contrast, for a spectrally hyperuniform field ($\alpha > 0$), substituting \eqref{eq:graph_scaling} and \eqref{eq:Veff_scaling} into \eqref{Var-Spr} yields
\begin{equation}
\mathrm{Var}\!\left(c(t)\right) \sim \left[V_{\mathrm{eff}}(t)\right]^{-(1 + \alpha/d_s)},
\end{equation}
which decays strictly faster than $1/V_{\mathrm{eff}}(t)$. 
This mirrors the defining real-space signature of Euclidean-space hyperuniformity, where the local volume-fraction variance inside a smooth Gaussian window of volume $V \sim R^d$ scales as $\sigma_V^2(R) \sim V^{-(1 + \alpha/d)}$, with the Euclidean dimension $d$ replaced by the graph's spectral dimension $d_s$ and the geometric window volume $V$ replaced by the diffusive volume $V_{\mathrm{eff}}(t)$.

\subsection{Direct-space interpretation via effective resistance}
\label{sec:dir_resistance}
Here, we show that graph-spectral hyperuniformity admits another exact direct-space interpretation in terms of the graph's \emph{effective resistance}. 
Specifically, we show that the time-integrated excess spreadability is directly related to the total dissipated power of an electric network whose resistors are connected with the graph's topology, and whose input and output currents correspond to the node signal.

Consider the time-integrated excess spreadability,
\begin{equation}
\tau_S \equiv \int_0^{\infty} \frac{\mathcal{S}(\infty) - \mathcal{S}(t)}{\phi_1}\,dt 
\label{eq:tau_s_spectral}
\end{equation}
which has the dimensions of time and is a measure of the characteristic equilibration timescale of the initial occupation pattern $\mathbf{c}(0)$. 
Integrating Eq. \eqref{eq:graph_spreadability} term by term gives
\begin{equation}
\tau_S = \frac{1}{N\phi_1\phi_2}\sum_{i=2}^{N} \frac{(\mathbf{u}_i \cdot \mathbf{f})^2}{\lambda_i} = \frac{\mathbf{f}^T L^+ \mathbf{f}}{N\phi_1\phi_2},
\label{eq:tauS_L+}
\end{equation}
where $L^+ = \sum_{i=2}^{N} \mathbf{u}_i \mathbf{u}_i^T/\lambda_i$ is the Moore--Penrose pseudoinverse (or discrete Green's function) of the graph Laplacian.

Physically, $\mathbf{f}^T L^+ \mathbf{f}$ has two equivalent direct-space interpretations.
Torquato and Chen showed that certain low-density cellular networks constructed from stealthy hyperuniform point patterns approach the upper bound on effective electrical conductivity \cite{torquato2018multifunctionality}. 
The present result identifies another way in which spatial organization influences electrical transport. 
Viewing the graph as an electrical resistive network of unit-conductance resistors, if current $f_i = \phi_1$ is injected at each occupied node ($i \in V_2$) and extracted at rate $\phi_2$ from each unoccupied node ($i \in V_1$), the resulting total Joule power is $\mathbf{f}^T L^+ \mathbf{f} = N\phi_1\phi_2\tau_S$. 
Thus, at fixed filling fraction, any rearrangement that lowers the integrated excess spreadability also lowers the power dissipated in sustaining that current pattern, even though every edge conductance is unchanged.

Another interpretation of $\mathbf{f}^T L^+ \mathbf{f}$ is by recognizing that $L^+$ determines the effective resistance $R_{ij}$ between any nodes $i$ and $j$ via
\begin{equation}
R_{ij} = L^+_{ii} + L^+_{jj} - 2L^+_{ij}.
\end{equation}
Thus,
\begin{equation}
\begin{split}
\mathbf{f}^T L^+ \mathbf{f} 
&=\sum_{i = 1}^N f_i \sum_{j = 1}^N L^+_{ij}f_j \\
&= -\frac{1}{2}\sum_{i,j = 1}^N f_if_j(R_{ij} - L_{ii}^+ - L_{jj}^+)\\
&= -\frac{1}{2}\sum_{i,j=1}^{N} f_i f_j R_{ij},
\end{split}
\label{eq:flf_resistance}
\end{equation}
where the third equality comes from the fact that $\sum_i f_i = 0$, so the second and third terms in the parentheses vanish.
In this form, $\mathbf{f}^T L^+ \mathbf{f}$ is the electrostatic energy of a binary ``one-component plasma'' on the graph, in which node signals interact via the resistance-distance kernel $-R_{ij}$ (the graph analogue of the Coulomb potential).

Separating the sum \eqref{eq:flf_resistance} into intra-phase and inter-phase pairs makes the geometric meaning transparent. Let $\bar{R}_{22} = |V_2|^{-2}\sum_{i,j\in V_2} R_{ij}$ and $\bar{R}_{11} = |V_1|^{-2}\sum_{i,j\in V_1} R_{ij}$ denote the mean pairwise effective resistances within the occupied and unoccupied subsets, respectively, and let $\bar{R}_{12} = (|V_1||V_2|)^{-1}\sum_{i\in V_1, j\in V_2} R_{ij}$ denote the mean resistance between them. Substituting the binary values of $f_i$ into the pairwise identity yields
\begin{equation}
\tau_S = N\phi_1\phi_2 \left(\bar{R}_{12} - \frac{\bar{R}_{11} + \bar{R}_{22}}{2}\right).
\label{eq:tau_s_energy_dist}
\end{equation}
Because effective resistance is a metric of negative type ($\sqrt{R_{ij}}$ embeds isometrically in Euclidean space), the quantity in the parenthesis is strictly positive and is recognized as the statistical \emph{energy distance} between the distributions of $V_1$ and $V_2$ in resistance space.

This relation clarifies what slow-mode suppression looks like in direct space. Unlike shortest-path distance, effective resistance accounts for all parallel pathways and topological bottlenecks simultaneously. 
Reducing $\tau_S$ requires maximizing the intra-phase resistances $\bar{R}_{11}$ and $\bar{R}_{22}$ (pushing like nodes apart in resistance distance) while minimizing the inter-phase resistance $\bar{R}_{12}$ (interleaving occupied and unoccupied nodes across every low-conductance cut so that diffusive currents cancel locally). 

For random occupations, integrating the random-signal spreadability \eqref{eq:rand_spreadability} yields the expected $\tau_S$:
\begin{equation}
\mathbb{E}_{\mathrm{rand}}[\tau_S] = \frac{1}{N-1}\sum_{i=2}^{N}\frac{1}{\lambda_i} = \frac{1}{2}\bar{R}_{\mathrm{all}},
\label{eq:tau_s_rand}
\end{equation}
where $\bar{R}_{\mathrm{all}} = [N(N-1)]^{-1}\sum_{i\neq j} R_{ij}$ is the mean effective resistance between distinct nodes (proportional to the Kirchhoff index of the graph \cite{kleinResistanceDistance1993}).
This random-signal limit recovers the recently established correspondence between effective graph resistance and cumulative heat dissipation under unweighted Laplacian diffusion~\cite{wangEffectiveGraphResistance2026}, which our formulation generalizes to arbitrary structured binary node signals via the resistance-space energy distance~\eqref{eq:tau_s_energy_dist}.

Importantly, $\tau_S$ is directly connected to the redness quantity $\mathcal{R}_s$ in blue-noise sampling \cite{parada2019blue} via $\tau_S = \mathcal{R}_s/\phi_1$.
Thus, our derivation gives $\mathcal{R}_s$ an exact physical and geometric meaning through resistive Joule dissipation and resistance-space energy distance.

\section{Methods}
\label{sec:methods}

\subsection{Models for combinatorial graphs}
\label{sec:models}

To test our graph-spectral hyperuniformity framework across a progression of geometric, fractal, and purely combinatorial topologies, we study four undirected, connected graph models spanning distinct spectral dimensions $d_s$, degrees of topological disorder, and spatial-embedding properties. Together, these models allow us to (i)~verify exact convergence to continuum Euclidean spreadability, (ii)~disentangle graph-spectral hyperuniformity from Euclidean hyperuniformity, (iii)~separate the role of the spectral dimension $d_s$ from the embedding dimension $d$, and (iv)~demonstrate hyperuniformity on a network with no natural Euclidean embedding.

\begin{enumerate}
    \item \emph{Two-dimensional periodic square lattice.}
    As a continuum-recovery benchmark, we consider an $n \times n$ periodic square mesh ($N = n^2$ vertices, uniform degree $z = 4$, lattice spacing $h$). Its combinatorial Laplacian reproduces the five-point finite-difference stencil for $-\nabla^2$ and has exact Fourier eigenvalues with spectral dimension $d_s = 2$, matching the Euclidean dimension $d = 2$. We use this regular lattice to verify that the graph spreadability quantitatively recovers the continuum spreadability--structure relation~\eqref{continuum_pragertorquato}~\cite{torquatoDiffusionSpreadabilityProbe2021} as the mesh size $h \to 0$ across nonhyperuniform, hyperuniform, and stealthy hyperuniform two-phase media.

    \item \emph{Two-dimensional periodic Poisson-induced Delaunay network.}
    To introduce topological disorder while retaining a natural two-dimensional Euclidean embedding, we generate $N = 2000$ uniformly distributed Poisson points on the periodic unit torus $[0, 1)^2$ and construct their periodic Delaunay triangulation ($E = 3N = 6000$ edges, mean degree $\bar{z} = 6$ with local degree fluctuations)~\cite{newbyPointPatternsNetworks2025,maherCharacterizingHyperuniformityDisordered2025}. Despite its irregular local connectivity, the network preserves a Euclidean-like spectral dimension $d_s = 2$, with a Fiedler eigenvalue $\lambda_2 \approx 0.0344$ and finite-size diffusion time $t^* = 1/\lambda_2 \approx 29$. Because the vertices carry physical coordinates in $\mathbb{R}^2$ drawn from a nonhyperuniform Poisson process, this model provides an ideal setting to contrast graph-spectral hyperuniformity of the binary signal against the Euclidean structure factor $S(k)$ of the occupied vertices~\cite{newbyStructuralPropertiesHyperuniform2024,newbyPointPatternsNetworks2025,maherCharacterizingHyperuniformityDisordered2025}.

    \item \emph{Sierpi\'nski gasket graph.}
    To decouple the spectral dimension from the Euclidean embedding dimension, we study the deterministic level-$m$ Sierpi\'nski gasket graph, focusing our optimization on level $m = 6$ ($N = 1095$ vertices, $E = 2187$ edges). Although canonically embedded in $\mathbb{R}^2$ ($d = 2$) with fractal dimension $d_f = \ln 3 / \ln 2 \approx 1.585$, its anomalous diffusion is governed by the exact spectral dimension $d_s = 2\ln 3 / \ln 5 \approx 1.365 < 2$~\cite{burioniRandomWalksGraphs2005}, with $\lambda_2 \approx 1.15 \times 10^{-3}$ and $t^* \approx 866$. Furthermore, its Laplacian spectrum exhibits high-multiplicity degeneracies and wide hierarchical spectral gaps arising from spectral decimation~\cite{degradoGradientsLaplacianEigenfunctions2008}, allowing us to examine how deterministic fractal spectral structure affects inverse binary optimization and relaxation dynamics.

    \item \emph{Critical Erd\H{o}s--R\'enyi percolation cluster.}
    Finally, to test our framework on a disordered network with no natural Euclidean embedding, we extract the largest connected component of an Erd\H{o}s--R\'enyi random graph of size $N_{\mathrm{ER}}$ at the percolation threshold ($p = 1/N_{\mathrm{ER}}$)~\cite{bollobasEvolutionRandomGraphs1984,pallaSpectralTransitionsNetworks2007}. For our optimization study, we use the largest cluster from $N_{\mathrm{ER}} = 40{,}000$, which has $N = 1556$ vertices and $E = 1555$ edges (forming a tree). In the large-cluster limit, critical Erd\H{o}s--R\'enyi clusters obey the Alexander--Orbach spectral dimension $d_s = 4/3 \approx 1.333$~\cite{milovanovTopologicalProofAlexanderOrbach1997,kozmaAlexanderOrbachConjectureHolds2009}, with $\lambda_2 \approx 8.15 \times 10^{-5}$ and $t^* \approx 12{,}277$. 
    Because its spectral dimension is nearly identical to that of the Sierpi\'nski gasket ($1.333$ vs.\ $1.365$) while its low-eigenvalue spectrum is disordered and non-degenerate, comparing the two models directly isolates the effects of deterministic spectral gaps and degeneracies from those of $d_s$ alone.
\end{enumerate}
\begin{figure*}[t]
    \centering
    \includegraphics[width=\textwidth]{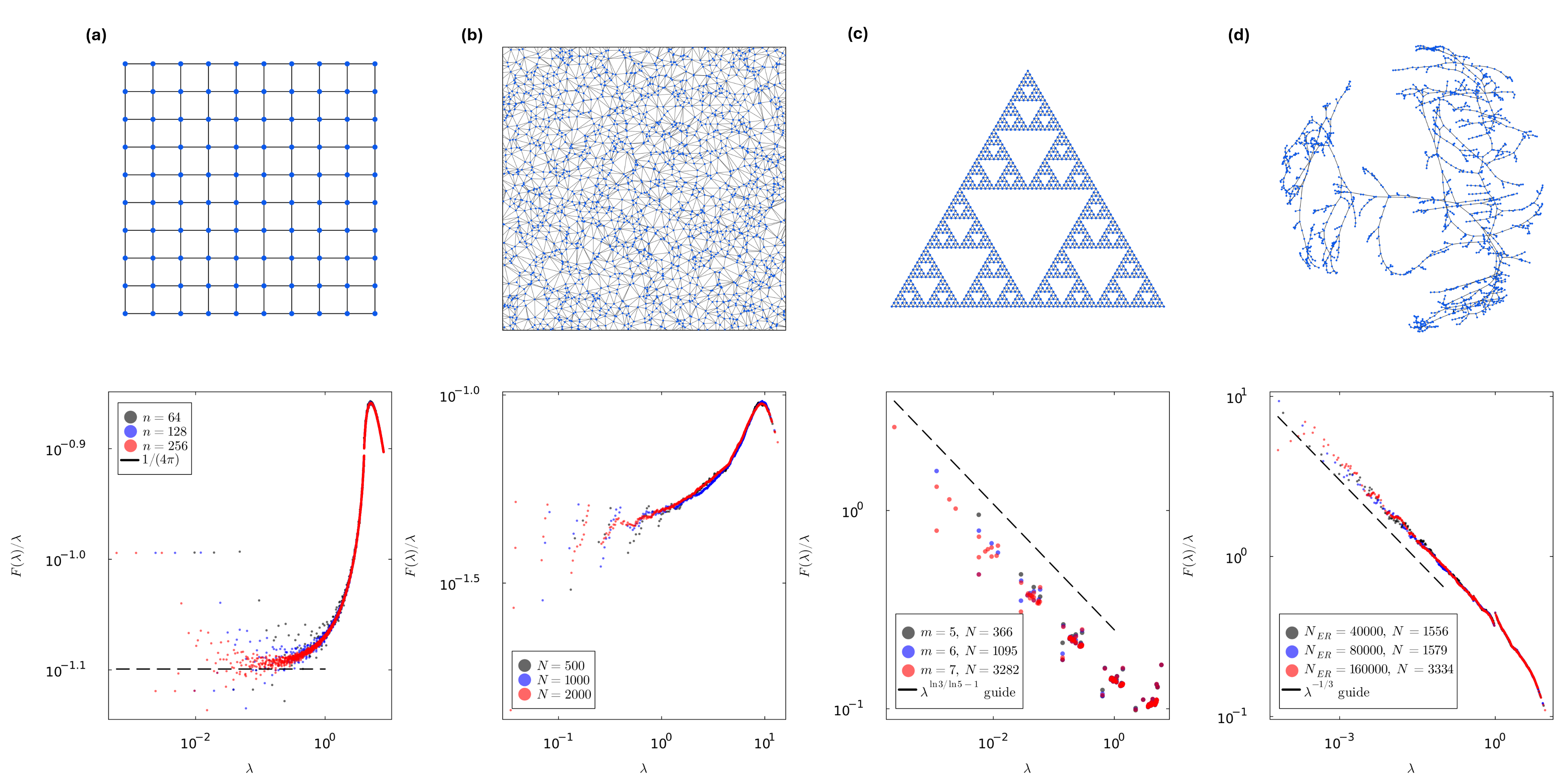}
    \caption{Representative topologies (top row) and rescaled cumulative Laplacian spectral densities $F(\lambda)/\lambda$ (bottom row, log--log axes) for the four combinatorial graph models studied in this work:
    (a)~two-dimensional periodic square lattice ($n \in \{64, 128, 256\}$; dashed line shows the exact continuum limit $F(\lambda)/\lambda \to 1/(4\pi)$),
    (b)~two-dimensional periodic Poisson-induced Delaunay triangulation ($N \in \{500, 1000, 2000\}$),
    (c)~Sierpi\'nski gasket graph ($m \in \{5, 6, 7\}$, $N \in \{366, 1095, 3282\}$; dashed line shows the $\lambda^{\ln 3/\ln 5 - 1}$ scaling guide), and
    (d)~largest connected component of a critical Erd\H{o}s--R\'enyi random graph ($N_{\mathrm{ER}} \in \{40{,}000, 80{,}000, 160{,}000\}$, yielding cluster sizes $N \in \{1556, 1579, 3334\}$, displayed on a force-directed layout; dashed line shows the $\lambda^{-1/3}$ scaling guide).
    Here $F(\lambda) = N^{-1}\sum_{i=2}^{N}\Theta(\lambda - \lambda_i)$ is the integrated density of states of the host graph Laplacian $L$, distinct from the occupation-dependent signal power spectrum $P(\lambda)$. Dividing by $\lambda$ highlights the contrast between $d_s = 2$ networks, which approach a constant plateau as $\lambda \to 0$, and $d_s < 2$ networks, which diverge as $\lambda^{d_s/2 - 1}$.}
    \label{fig:models_dos}
\end{figure*}
% color of nodes is blue

Fig.~\ref{fig:models_dos} displays representative graph topologies alongside the rescaled cumulative Laplacian spectral density $F(\lambda)/\lambda$ across three system sizes per model, where
\begin{equation}
    F(\lambda) = \frac{1}{N} \sum_{i=2}^{N} \Theta(\lambda - \lambda_i)
    \label{eq:cumulative_dos}
\end{equation}
is the integrated density of states of $L$ and $\Theta(\cdot)$ is the Heaviside step function. We emphasize that $F(\lambda)$ is an intrinsic topological property of the host graph $G$ alone and should not be confused with the occupation-dependent graph Fourier power spectrum $P(\lambda)$ of a binary signal. Integrating Eq.~\eqref{eq:spectral_dim} yields the small-$\lambda$ scaling
\begin{equation}
    \frac{F(\lambda)}{\lambda} \sim \lambda^{\frac{d_s}{2} - 1}, \qquad \lambda \to 0.
    \label{eq:cumulative_dos_scaling}
\end{equation}
Dividing $F(\lambda)$ by $\lambda$ cleanly separates the two-dimensional networks from the lower-dimensional fractal and tree topologies. For both the periodic square lattice [Fig.~\ref{fig:models_dos}(a)] and the periodic Delaunay network [Fig.~\ref{fig:models_dos}(b)], $F(\lambda)/\lambda$ collapses onto a flat horizontal plateau as $\lambda \to 0$ (matching the exact continuum limit $1/(4\pi)$ on the square lattice), confirming $d_s = 2$. In contrast, both the Sierpi\'nski gasket [Fig.~\ref{fig:models_dos}(c)] and the critical Erd\H{o}s--R\'enyi cluster [Fig.~\ref{fig:models_dos}(d)] diverge at small $\lambda$ along their theoretical power laws $\lambda^{\ln 3/\ln 5 - 1} \approx \lambda^{-0.317}$ and $\lambda^{-1/3}$, respectively. Comparing panels~(c) and~(d) also highlights the structural difference between the two $d_s \approx 4/3$ networks: whereas the disordered Erd\H{o}s--R\'enyi cluster exhibits a smooth, continuous collapse across system sizes, the deterministic Sierpi\'nski gasket breaks into discrete clusters separated by wide spectral gaps.

\subsection{Construction of hyperuniform signals via inverse spectral optimization}
\label{sec:methods_opt}

To construct binary node signals $\mathbf{c} \equiv \mathbf{c}(0) \in \{0, 1\}^N$ whose low-frequency graph Fourier power spectrum $P(\lambda_i) = |\hat{c}_i|^2 / (\phi_1 \phi_2)$ (where $\hat{c}_i = \mathbf{u}_i \cdot \mathbf{c}$) matches a prescribed target $P_{\mathrm{targ}}(\lambda)$ below a cutoff $\Lambda$, we choose $\Lambda$ such that the targeted band $(0, \Lambda)$ contains approximately $\chi = 10\%$ of the nonzero Laplacian eigenmodes without splitting any degenerate eigenspace. 
We then minimize the $\lambda$-integrated relative squared error over all $M$ nonzero modes in $(0, \Lambda)$:
\begin{equation}
\mathcal{E}(c) = \sum_{k=1}^{G} \mu_k \left[\frac{\bar{P}_k}{P_{\mathrm{targ}}(\bar{\lambda}_k)} - 1\right]^2, \quad  \bar{P}_k = \frac{1}{\vert{}g_k\vert{}} \sum_{i \in g_k} P(\lambda_i),
\label{eq:methods_cost}
\end{equation}
where $G$ is the number of \textit{distinct} eigenvalues $\lambda_k$ in $(0, \Lambda)$, $g_k$ is the $k$-th distinct eigenspace (with eigenvalue $\bar{\lambda}_k$ and multiplicity $\vert{}g_k\vert{}$), and $\mu_k$ are the normalized trapezoidal quadrature weights of the eigenvalues (so that $\sum_{k=1}^G \mu_k = 1$).
Penalizing relative error rather than absolute error enforces uniform fidelity across the entire targeted band down to $\lambda_2$, even when $P_{\mathrm{targ}}(\lambda)$ spans several orders of magnitude, while weighting by $\mu_k$ accounts for the nonuniform spacing of Laplacian eigenvalues.

We minimize $\mathcal{E}(\mathbf{c})$ at fixed occupied fraction $\phi_2$ using simulated annealing (SA). Starting from a uniformly random binary signal $\mathbf{c}(0) \in \{0, 1\}^N$ with $\sum_{i=1}^{N} c_i{(0)} = N\phi_2$, each Monte Carlo proposal swaps a randomly selected occupied vertex $j$ ($c_j = 1$) with a randomly selected unoccupied vertex $k$ ($c_k = 0$), strictly conserving $\phi_2$.  
Moves are accepted according to the Metropolis criterion $\min\!\left(1, \exp[(\mathcal{E}_{\mathrm{curr}} - \mathcal{E}_{\mathrm{new}})/T]\right)$. The temperature $T$ is cooled geometrically ($T \leftarrow \eta T$) from an initial temperature $T_\mathrm{initial}$ down to $T_\mathrm{final}$ (or until the acceptance ratio vanishes), performing $n_{\mathrm{sweeps}} N$ proposals at each temperature to maintain quasi-equilibrium. 
Following SA, we apply a deterministic greedy single-swap polish until no $1 \leftrightarrow 0$ swap decreases $\mathcal{E}(\mathbf{c})$. 
To obtain smooth spectral and transport statistics on a fixed graph, we average $P(\lambda)$ and all dynamical observables over an ensemble of $K$ independent SA realizations initialized from distinct random seeds.
The parameters of the SA algorithm are given in Sec. \ref{app:sa_protocol}.

We characterize the optimized binary field $\mathbf{c}$ through the normalized excess spreadability, which by Eq.~\eqref{Var-Spr} equals the normalized spatial concentration variance evaluated at half the diffusion time.
To compare spatial homogenization visually across different occupation patterns, we display the centered concentration deviation $\mathbf{c}(t) - \phi_2 \mathbf{1}$ at the time $t$ at which the exact random-occupation baseline reaches $[\mathcal{S}_{\mathrm{rand}}(\infty) - \mathcal{S}_{\mathrm{rand}}(t)]/\phi_1 = 0.01$.

Finally, to contrast graph-spectral hyperuniformity against conventional Euclidean hyperuniformity, we compute the Euclidean structure factor of the $N\phi_2$ occupied vertices $\{\mathbf{r}_j\}$ in the case of the Poisson-induced Delaunay network:
\begin{equation}
    S(\mathbf{k}) = \frac{1}{N\phi_2} \left| \sum_{j=1}^{N\phi_2} e^{-i \mathbf{k} \cdot \mathbf{r}_j} \right|^2,
    \label{eq:methods_sk}
\end{equation}
over nonzero reciprocal-lattice wavevectors $\mathbf{k} = (2\pi/L_{\mathrm{box}})(n_x, n_y)$ of the periodic domain of side $L_{\mathrm{box}}$, radially averaged in bins of the dimensionless wave number $k \rho^{-1/2}$, where $\rho = N\phi_2 / L_{\mathrm{box}}^2$ is the Euclidean number density of occupied vertices. 
Because a single realization of a disordered host Poisson point pattern exhibits substantial finite-sample fluctuations, we generate an ensemble of $40$ independent Poisson host point patterns, construct the Delaunay triangulation and Laplacian eigenbasis of each host independently, optimize one binary signal per host, and ensemble-average $S(k)$ over all $40$ independent host--signal pairs.

\section{Results for Graph-Spectral Hyperuniformity}
\label{sec:res}

\subsection{Recovery of continuum spreadability of two-phase media in Euclidean space}
\label{sec:results_continuum}

Before applying the graph spreadability formalism to disordered and non-Euclidean networks, we verify that it quantitatively recovers the continuum spreadability--structure relation~\cite{torquatoDiffusionSpreadabilityProbe2021} when specialized to a regular lattice discretization of Euclidean space.
Consider a two-dimensional periodic square lattice of $n \times n$ vertices ($N = n^2$) in a box of side length $L_{\mathrm{box}}$ with uniform lattice spacing $h = L_{\mathrm{box}}/n$.
For a continuum diffusivity $D$, the discrete diffusion equation $\dot{\mathbf{c}}(t) = -(D/h^2)L\mathbf{c}(t)$ approximates $\partial_t c = D\nabla^2 c$, where $L$ is the combinatorial graph Laplacian.
The orthonormal eigenvectors of $L$ are the discrete two-dimensional Fourier modes, with exact eigenvalues
\begin{equation}
\begin{split}
    \lambda(m_x, m_y) = 4\sin^2\!\left(\frac{\pi m_x}{n}\right) + 4\sin^2\!\left(\frac{\pi m_y}{n}\right),\\ \qquad m_x, m_y \in \{0, 1, \dots, n-1\}.
\end{split}
\end{equation}
In the long-wavelength limit ($k_\nu h \ll 1$, where $k_\nu = 2\pi m_\nu / L_{\mathrm{box}}$ for $\nu \in \{x, y\}$), the rescaled eigenvalues obey $\lambda(m_x, m_y)/h^2 = k^2 + \mathcal{O}(h^2 k^4)$, which gives a constant low-eigenvalue spectral density and spectral dimension $d_s = 2$, matching the Euclidean dimension $d = 2$.
Substituting these eigenmodes into Eq.~\eqref{eq:graph_spreadability} yields
\begin{equation}
\begin{split}
    &\frac{\mathcal{S}(\infty) - \mathcal{S}(t)}{\phi_1}
    = \frac{\mathrm{Var}[c(t/2)]}{\phi_1 \phi_2}\\
    &= \frac{\sum_{(m_x, m_y) \neq (0,0)} |\hat{c}(m_x, m_y)|^2 \exp\!\left[-\lambda(m_x, m_y)\frac{D t}{h^2}\right]}{N^2 \phi_1 \phi_2},
\end{split}
\end{equation}
where $\hat{c}(m_x, m_y)$ is the discrete two-dimensional Fourier transform of the binary occupation field $\mathbf{c}(0)$.
Thus, on a periodic square lattice, the graph spectral power $|\mathbf{u}_i \cdot \mathbf{c}(0)|^2$ coincides directly with the discrete spectral density $\tilde{\chi}_{V_2}(\mathbf{k})$ of the digitized two-phase microstructure, and the graph spreadability reduces to the continuum relation~\eqref{continuum_pragertorquato} in the simultaneous limit $h \to 0$ and $L_{\mathrm{box}} = nh \to \infty$.

\begin{figure*}[t]
    \centering
    \includegraphics[width=0.8\textwidth]{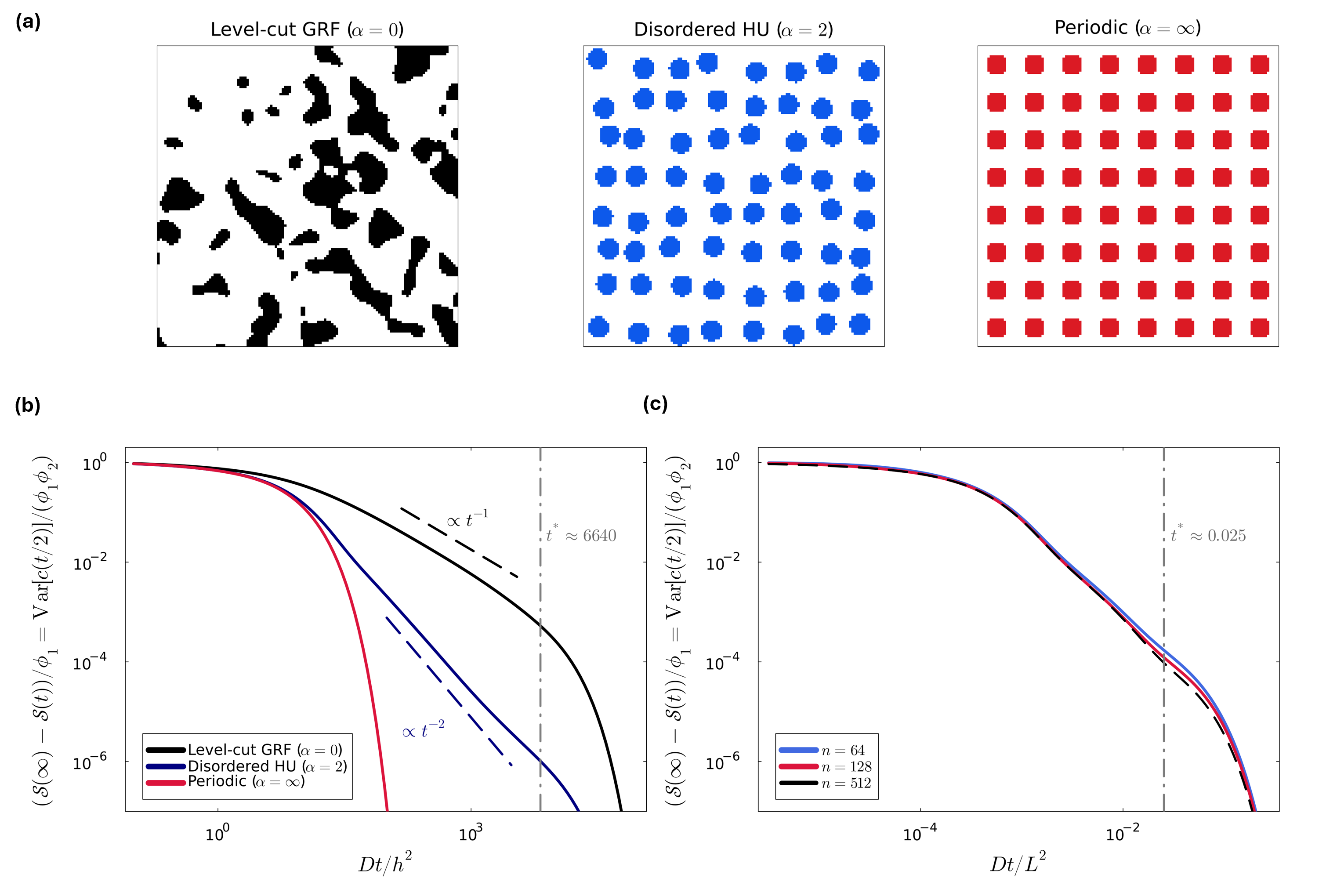}
    \caption{Recovery of continuum Euclidean spreadability on periodic two-dimensional $n \times n$ square-lattice graphs ($\phi_2 = 0.25$).
    (a)~Representative $128 \times 128$ subregions of the $n = 512$ binary occupation fields for the level-cut Gaussian random field ($\alpha = 0$, black), disordered hyperuniform jittered disk array ($\alpha = 2$, blue), and periodic square disk array ($\alpha = \infty$, red).
    (b)~Normalized excess spreadability $[\mathcal{S}(\infty) - \mathcal{S}(t)]/\phi_1 = \mathrm{Var}[c(t/2)]/(\phi_1\phi_2)$ versus dimensionless lattice time $Dt/h^2$ on the $n = 512$ grid (averaged over $20$ realizations for the disordered ensembles). Dashed lines show the predicted pre-asymptotic power laws $\propto t^{-1}$ and $\propto t^{-2}$ prior to the finite-size crossover $t^* = 1/\lambda_2 \approx 6640$ (vertical dash-dotted line).
    (c)~Lattice refinement ($h = L_{\mathrm{box}}/n \to 0$) for a fixed realization of the disordered hyperuniform ($\alpha = 2$) jittered disk array ($8 \times 8$ disks in $[0, L_{\mathrm{box}})^2$) digitized at $n = 64$, $128$, and $512$ versus physical time $Dt/L_{\mathrm{box}}^2$ (denoted $Dt/L^2$ on the axis), showing convergence across both the power-law regime and the finite-size exponential turnover past $t^* = 1/(4\pi^2) \approx 0.025$.}
    \label{fig:continuum_recovery}
\end{figure*}

To test this correspondence numerically across distinct structural classes, we digitize three canonical two-dimensional binary microstructures at fixed occupation fraction $\phi_2 = 0.25$ onto a periodic square lattice of side $n = 512$ ($N = 262{,}144$):
(i)~a nonhyperuniform ($\alpha = 0$) level-cut Gaussian random field (GRF) obtained by thresholding Gaussian-filtered white noise with correlation length $\ell = r_{\mathrm{disk}} \approx 4.5h$,
(ii)~a disordered hyperuniform ($\alpha = 2$) medium formed by a perturbed square array of identical disks of period $a = 16h$, radius $r_{\mathrm{disk}} = a\sqrt{\phi_2/\pi} \approx 4.5h$, and uniform independent center jitter $\pm 0.2a$ in each coordinate, and
(iii)~a periodic (stealthy hyperuniform, $\alpha = \infty$) square array of identical disks with the same period $a = 16h$.
Representative $128 \times 128$ subregions of these three occupation fields are shown in Fig.~\ref{fig:continuum_recovery}(a); for the two disordered ensembles, the spreadability is averaged over $20$ independent realizations.

Figure~\ref{fig:continuum_recovery}(b) shows the resulting normalized excess spreadabilities versus dimensionless lattice time $Dt/h^2$.
Because all three microstructures share the same characteristic domain scale ($\approx 4.5h$), their short-time curves overlap before separating into the three canonical Euclidean scaling regimes prior to the finite-size crossover $t^* = 1/\lambda_2 = [4\sin^2(\pi/512)]^{-1} \approx 6640$:
the level-cut GRF decays as $t^{-1}$ (matching $t^{-d_s/2}$ for $\alpha = 0$),
the disordered hyperuniform disk array exhibits the accelerated decay $t^{-2}$ (matching $t^{-(d_s+\alpha)/2}$ for $\alpha = 2$), and
the periodic disk array decays exponentially at a rate $\sim (2\pi h/a)^2$ set by the smallest nonzero reciprocal lattice vector of the disk array rather than by the box size $n$.
Beyond $t^* \approx 6640$, both disordered curves cross over cleanly to finite-size exponential decay governed by $\lambda_2$.

To quantify lattice-discretization effects directly, Fig.~\ref{fig:continuum_recovery}(c) tracks the graph spreadability of a single fixed realization of the disordered hyperuniform ($\alpha = 2$) jittered disk array ($8 \times 8$ disks in $[0, L_{\mathrm{box}})^2$, $\phi_2 = 0.25$) digitized at increasing grid resolutions $n \in \{64, 128, 512\}$ ($h = L_{\mathrm{box}}/n$) versus physical time $Dt/L_{\mathrm{box}}^2$.
As $n$ increases, the discrete curves collapse tightly onto one another across both the intermediate power-law regime and the finite-size exponential turnover past $t^* = 1/(4\pi^2) \approx 0.025$ (corresponding to the continuum fundamental mode $k_{\min} = 2\pi/L_{\mathrm{box}}$).
Together, these results confirm that combinatorial graph spreadability faithfully recovers continuum Euclidean spreadability and preserves its exact sensitivity to long-wavelength structural order.

\subsection{Two-dimensional Poisson-induced Delaunay graph}
\label{sec:results_delaunay}

We next apply the spectral optimization framework to the $N = 2000$ two-dimensional periodic Delaunay network described in Sec.~\ref{sec:models}, which has spectral dimension $d_s = 2$ and finite-size diffusion time $t^* = 1/\lambda_2 \approx 29$.
Fixing the occupied fraction at $\phi_2 = 1/2$, we target all $M = N/10 = 200$ nonzero eigenmodes below the cutoff $\Lambda = 1.866$ and average over $20$ independent simulated-annealing realizations for two power-law hyperuniform targets:
$P_{\mathrm{targ}}(\lambda) = \lambda/\Lambda$ ($\alpha = 2$) and $P_{\mathrm{targ}}(\lambda) = (\lambda/\Lambda)^3$ ($\alpha = 6$).
The power spectrum beyond $\Lambda$ is left unconstrained.

\begin{figure*}[htp]
    \centering
    \includegraphics[width=0.9\textwidth]{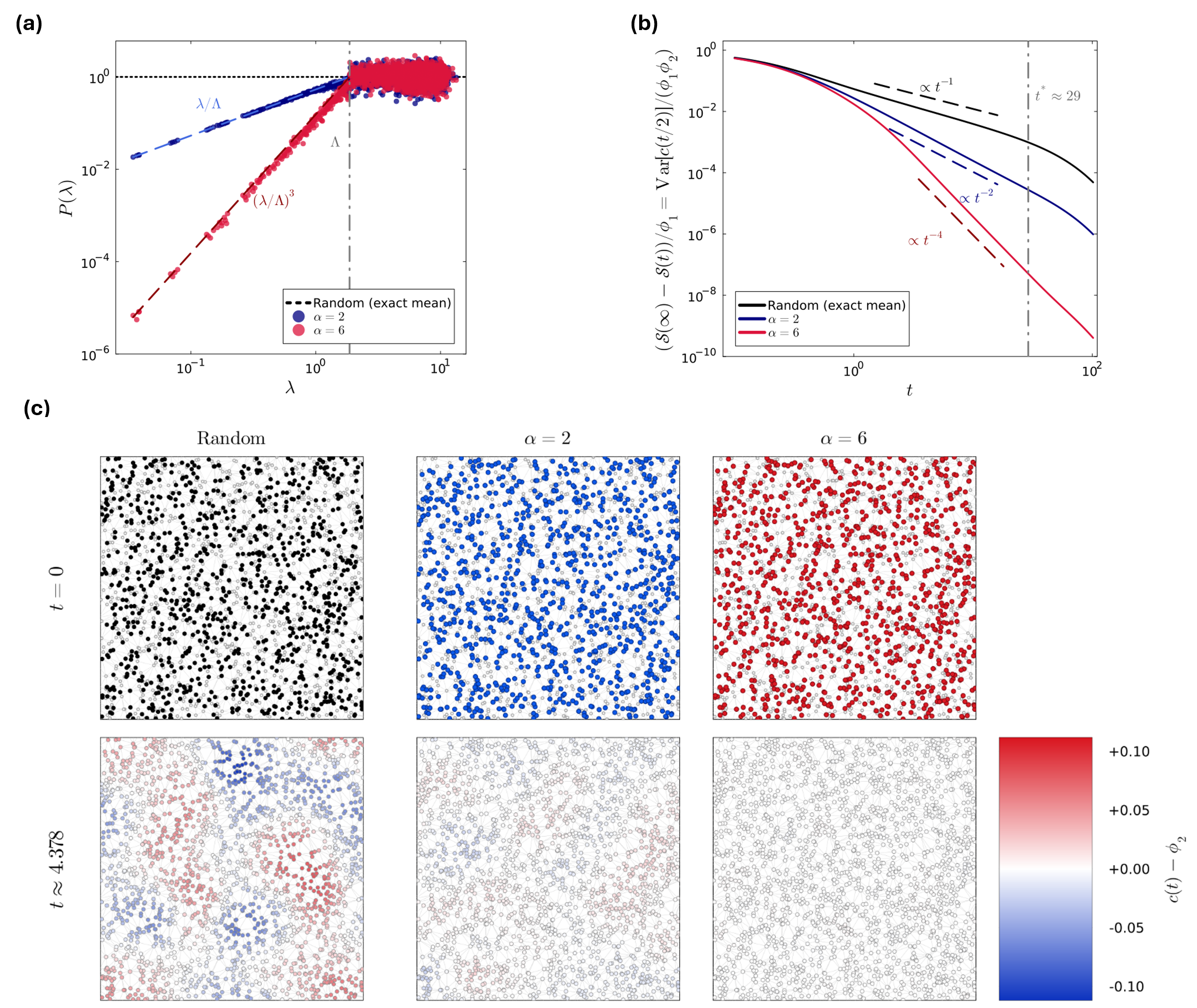}
    \caption{Spectral optimization and diffusive homogenization of binary node signals on the $N = 2000$ two-dimensional periodic Delaunay network ($\phi_2 = 1/2$).
    (a)~Ensemble-averaged normalized graph Fourier power spectra $P(\lambda)$ over $20$ simulated-annealing realizations targeting $P_{\mathrm{targ}}(\lambda) = \lambda/\Lambda$ ($\alpha = 2$, blue) and $P_{\mathrm{targ}}(\lambda) = (\lambda/\Lambda)^3$ ($\alpha = 6$, red) below the cutoff $\Lambda = 1.866$ (vertical dash-dotted line).
    Dashed lines indicate the power-law targets, and the horizontal dotted line marks the exact mean power spectrum for a random occupation signal.
    (b)~Normalized excess spreadability $[\mathcal{S}(\infty) - \mathcal{S}(t)]/\phi_1$, which equals the normalized concentration variance $\mathrm{Var}[c(t/2)]/(\phi_1\phi_2)$, for the exact random mean (black), $\alpha = 2$ (blue), and $\alpha = 6$ (red). Dashed guide lines show the predicted pre-asymptotic power laws $t^{-1}$, $t^{-2}$, and $t^{-4}$ prior to the finite-size crossover $t^* \approx 29$ (vertical dash-dotted line).
    (c)~Representative direct-space snapshots at $t = 0$ (top row; filled markers denote occupied nodes) and centered diffused fields $c(t) - \phi_2$ at $t \approx 4.378$ (bottom row, shared color scale) for the random, $\alpha = 2$, and $\alpha = 6$ signals.}
    \label{fig:delaunay_summary}
\end{figure*}

Figure~\ref{fig:delaunay_summary}(a) shows the ensemble-averaged normalized power spectra $P(\lambda)$ on log--log axes.
Over nearly two decades in $\lambda$ down to the Fiedler eigenvalue $\lambda_2$, both optimized ensembles closely track their prescribed power laws:
the $\alpha = 2$ ensemble (blue) follows $\lambda/\Lambda$ down to $P(\lambda_2) \sim 2 \times 10^{-2}$, while the $\alpha = 6$ ensemble (red) follows $(\lambda/\Lambda)^3$, suppressing the lowest-frequency spectral weight by more than five orders of magnitude relative to the random baseline ($P(\lambda_2) \lesssim 10^{-5}$).
Above the cutoff $\Lambda$, both ensembles return to the exact uncorrelated random mean $P \approx 1$.

The resulting normalized excess spreadabilities $[\mathcal{S}(\infty) - \mathcal{S}(t)]/\phi_1$, or equivalently the normalized node-concentration variance $\mathrm{Var}[c(t/2)]/(\phi_1\phi_2)$, are shown in Fig.~\ref{fig:delaunay_summary}(b).
With $d_s = 2$, Eq.~\eqref{eq:graph_scaling} predicts a power-law decay $\propto t^{-(2+\alpha)/2}$ prior to the finite-size crossover at $t^* \approx 29$.
The spreadability curves confirm this prediction across all three regimes: the exact random baseline ($\alpha = 0$, black) decays as $t^{-1}$, the $\alpha = 2$ ensemble (blue) decays as $t^{-2}$, and the $\alpha = 6$ ensemble (red) decays as $t^{-4}$.
Because the low-eigenvalue modes are strongly suppressed, this accelerated relaxation produces a dramatic reduction in both excess spreadability and real-space concentration variance:
by $t = 10^2$, the $\alpha = 2$ and $\alpha = 6$ curves lie roughly two and five orders of magnitude, respectively, below the random reference.

Figure~\ref{fig:delaunay_summary}(c) illustrates the corresponding direct-space homogenization for representative node occupation configurations at $t = 0$ (top row) and $t \approx 4.378$ (bottom row), the time at which the exact random baseline reaches $[\mathcal{S}_{\mathrm{rand}}(\infty) - \mathcal{S}_{\mathrm{rand}}(t)]/\phi_1 = 0.01$.
The diffused fields are plotted as centered concentration fluctuations $\mathbf{c}(t) - \phi_2 \mathbf{1}$.
By $t \approx 4.378$, which is well before the finite-size crossover time $t^* \approx 29$, pronounced positive and negative concentration patches still persist under random initial occupation.
In contrast, large-scale fluctuations are substantially diminished in the $\alpha = 2$ field and nearly eliminated in the $\alpha = 6$ field, which has already relaxed almost uniformly to $\phi_2$.

\subsubsection*{Relationship to hyperuniformity of point configurations in Euclidean space}

\begin{figure}[htp]
    \centering
    \includegraphics[width=0.7\linewidth]{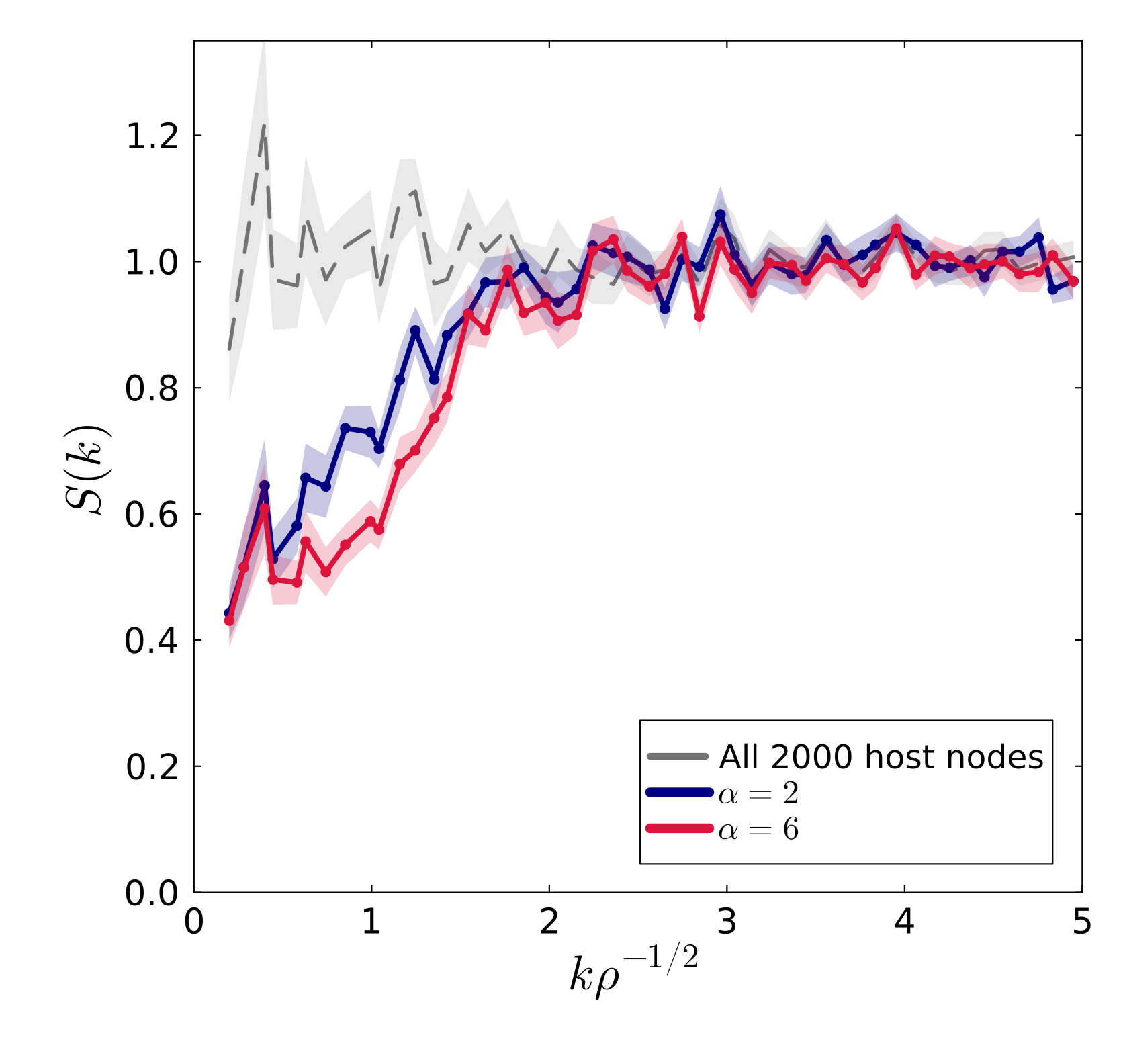}
    \caption{Euclidean structure factor $S(k)$ of the embedded vertex coordinates on the $N = 2000$ periodic Delaunay network, plotted against $k\rho^{-1/2}$ (where $\rho$ is the Euclidean number density of the occupied nodes) and averaged over $40$ independent Poisson host realizations.
    The dashed gray curve shows $S_{\mathrm{host}}(k) \approx 1$ for all $2000$ host vertices, while the blue and red curves show $S_{\mathrm{occ}}(k)$ for the occupied vertices ($\phi_2 = 1/2$) in the $\alpha = 2$ and $\alpha = 6$ spectrally hyperuniform ensembles, respectively; shaded bands indicate the standard deviation across realizations.
    Rather than vanishing as $k \to 0$, $S_{\mathrm{occ}}(k)$ approaches $\phi_2 S_{\mathrm{host}}(k) \approx 0.5$ at small $k$ and recovers the uncorrelated limit $S_{\mathrm{occ}}(k) \approx 1$ near the predicted cutoff wave number $k_\Lambda \rho^{-1/2} \approx 1.59$ ($10\%$ mode cutoff, $\Lambda = 1.866$).}
    \label{fig:delaunay_euclidean_sk}
\end{figure}

Here, we investigate the distinction between graph-spectral and Euclidean hyperuniformity using the Poisson-induced Delaunay network as an example.
We show that although the optimized signals are strongly hyperuniform in the Laplacian eigenbasis, the point pattern formed by the Euclidean coordinates of the occupied vertices alone is \emph{not} hyperuniform in $\mathbb{R}^2$.

Writing the occupation indicator as $c_a = \phi_2 + f_a$, the Fourier density of the occupied sites decomposes in Euclidean space as
\begin{equation}
    \hat{\rho}_{\mathrm{occ}}(\mathbf{k}) = \phi_2 \hat{\rho}_{\mathrm{host}}(\mathbf{k}) + \hat{f}(\mathbf{k}).
    \label{rho_occ_decomposition}
\end{equation}
Suppressing the low-eigenvalue Laplacian modes drives the long-wavelength field fluctuations $\hat{f}(\mathbf{k}) \to 0$ as $k \to 0$, leaving the occupied subset to inherit the long-wavelength density fluctuations of the underlying Poisson host network scaled by $\phi_2$:
\begin{equation}
S_{\mathrm{occ}}(\mathbf{k}) = \frac{1}{N\phi_2} |\hat{\rho}_{\mathrm{occ}}(\mathbf{k})|^2 \xrightarrow{k \to 0} \phi_2 S_{\mathrm{host}}(\mathbf{k}).
\label{Sk_occ}
\end{equation}

Figure~\ref{fig:delaunay_euclidean_sk} confirms this behavior across $40$ independent Poisson-induced Delaunay realizations, plotted against the dimensionless wave number $k\rho^{-1/2}$ (where $\rho = \phi_2 N / L_{\mathrm{box}}^2$ is the Euclidean number density of the occupied nodes).
Whereas the host Delaunay vertices exhibit a flat Poisson structure factor $S_{\mathrm{host}}(k) \approx 1$, both the $\alpha = 2$ and $\alpha = 6$ occupied subsets approach $S_{\mathrm{occ}}(k) \approx \phi_2 = 0.5$ at the smallest wave numbers---even inheriting the finite-size fluctuations of $S_{\mathrm{host}}(k)$ at half amplitude (e.g., near $k\rho^{-1/2} \approx 0.4$).
Consistent with its stronger low-frequency suppression, the $\alpha = 6$ ensemble remains closer to $0.5$ before rising back to the uncorrelated random-thinning limit $S_{\mathrm{occ}}(k) = \phi_2 S_{\mathrm{host}}(k) + (1 - \phi_2) \approx 1$.

The crossover wave number $k_\Lambda$ where $S_{\mathrm{occ}}(k)$ returns to unity is directly predicted by the spectral optimization cutoff, which targets the lowest $10\%$ of modes ($M/N = 0.10$, corresponding to $\Lambda = 1.866$). Equating $M$ to the number of two-dimensional Fourier modes inside a disk of radius $k_\Lambda$, $M = L_{\mathrm{box}}^2 k_\Lambda^2 / (4\pi)$, yields a system-size-independent estimate
\begin{equation}
k_\Lambda \rho^{-1/2} = \sqrt{\frac{4\pi M}{N\phi_2}} = \sqrt{0.8\pi} \approx 1.59.
\end{equation}
This estimate agrees quantitatively with Fig.~\ref{fig:delaunay_euclidean_sk}, where both ensembles merge into the uncorrelated plateau $S_{\mathrm{occ}}(k) \approx 1$ around $k\rho^{-1/2} \approx 1.5\text{--}1.6$.
The accelerated diffusive homogenization in Fig.~\ref{fig:delaunay_summary} is therefore governed intrinsically by the graph Laplacian spectrum rather than by Euclidean hyperuniformity of the embedded vertex coordinates.

We remark that the decomposition~\eqref{rho_occ_decomposition} implies a direct corollary for networks embedded in Euclidean space:
If the host node pattern is Euclidean-hyperuniform ($S_{\mathrm{host}}(k) \to 0$) and the occupation signal is graph-spectral hyperuniform ($\hat{f}(\mathbf{k}) \to 0$), then the embedded occupied nodes form a Euclidean-hyperuniform point pattern.

\subsection{Sierpi\'nski gasket graph}
\label{sec:results_sierpinski}

\begin{figure*}[htp]
    \centering
    \includegraphics[width=0.9\textwidth]{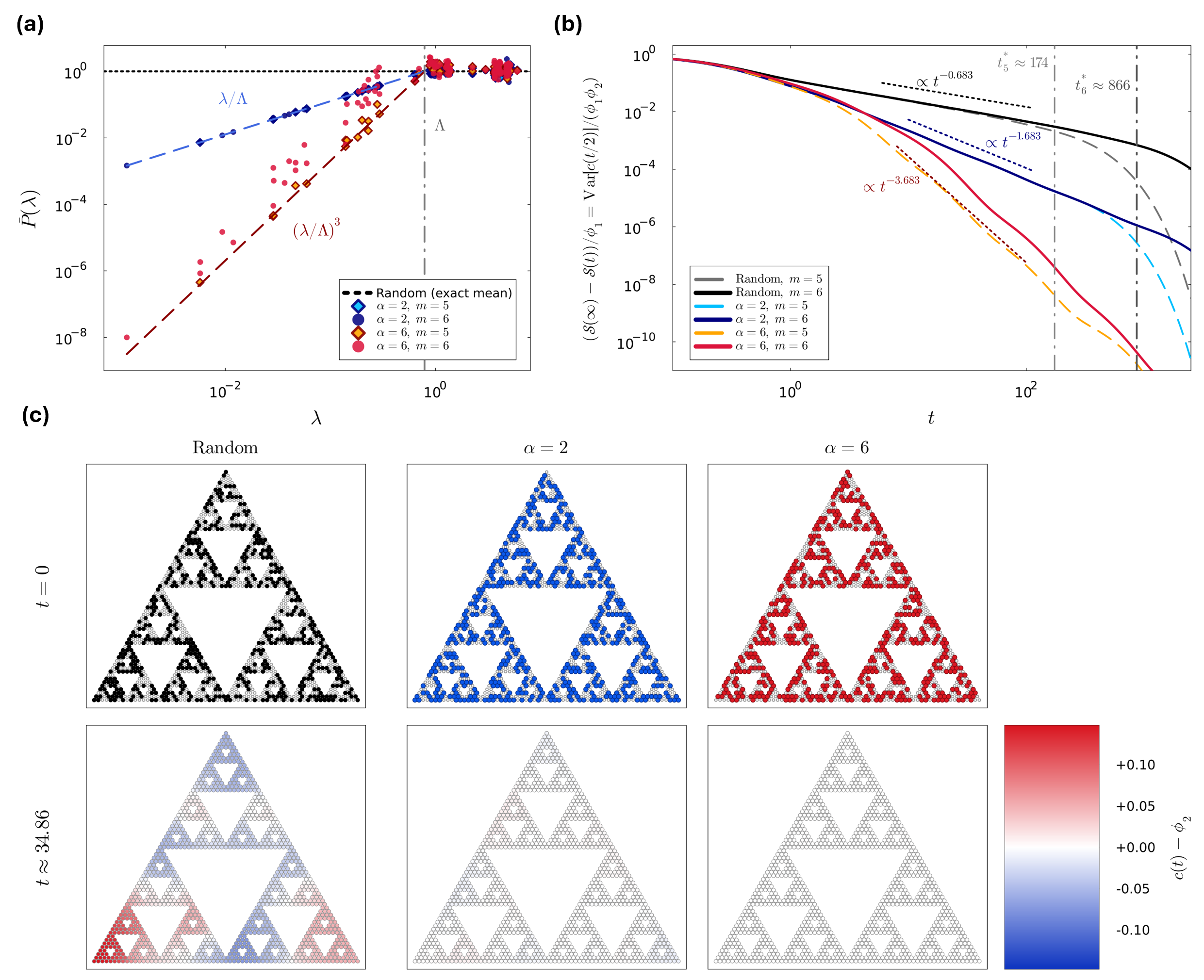}
    \caption{Spectral optimization and diffusive homogenization of binary node signals on the Sierpi\'nski gasket graph at levels $m = 5$ ($N = 366$, $E = 729$, $\phi_2 = 1/2$) and $m = 6$ ($N = 1095$, $E = 2187$, $N\phi_2 = 547$, $\phi_2 \approx 1/2$).
    (a)~Ensemble-averaged normalized graph Fourier power spectra $P(\lambda)$ over $20$ simulated-annealing realizations targeting $P_{\mathrm{targ}}(\lambda) = \lambda/\Lambda$ ($\alpha = 2$; blue diamonds for $m = 5$, dark blue circles for $m = 6$) and $P_{\mathrm{targ}}(\lambda) = (\lambda/\Lambda)^3$ ($\alpha = 6$; orange diamonds for $m = 5$, red circles for $m = 6$) below the spectral-gap cutoff $\Lambda = 0.787$ (vertical dash-dotted line).
    Dashed lines indicate the power-law targets, and the horizontal dotted line marks the exact mean power spectrum for a random occupation signal.
    (b)~Normalized excess spreadability $[\mathcal{S}(\infty) - \mathcal{S}(t)]/\phi_1 = \mathrm{Var}[c(t/2)]/(\phi_1\phi_2)$ comparing $m = 5$ (dashed curves) and $m = 6$ (solid curves) for the exact random mean (gray/black), $\alpha = 2$ (light/dark blue), and $\alpha = 6$ (orange/red). Dashed guide lines show the predicted pre-asymptotic power laws $t^{-0.683}$, $t^{-1.683}$, and $t^{-3.683}$ set by $d_s = 2\ln 3/\ln 5 \approx 1.365$; vertical dash-dotted lines mark the finite-size crossovers $t_5^* \approx 174$ ($m = 5$) and $t_6^* \approx 866$ ($m = 6$), illustrating the widening of the pre-asymptotic scaling window with increasing $N$.
    (c)~Representative direct-space snapshots for the level-$6$ gasket at $t = 0$ (top row; filled markers denote occupied nodes) and centered diffused fields $c(t) - \phi_2$ at $t \approx 34.86$ (bottom row, shared color scale) for the random, $\alpha = 2$, and $\alpha = 6$ signals.}
    \label{fig:sierpinski_summary}
\end{figure*}

We next apply the same spectral optimization algorithm to the deterministic Sierpi\'nski gasket graph, which has spectral dimension $d_s = 2\ln 3 / \ln 5 \approx 1.365$.
To test both spectral control and finite-size scaling of the pre-asymptotic regime, we optimize signals on level $m = 6$ ($N = 1095$, $E = 2187$, $N\phi_2 = 547$, $t_6^* = 1/\lambda_2 \approx 866$) alongside level $m = 5$ ($N = 366$, $E = 729$, $N\phi_2 = 183$, $t_5^* = 1/\lambda_2 \approx 174$) using the same spectral-gap cutoff $\Lambda = 0.787$, which avoids splitting any degenerate eigenspace.
On the level-$6$ gasket, the targeted band contains $M = 122$ nonzero modes, covering $\chi = 11.1\%$ of the spectrum spanning $G = 35$ distinct eigenvalues.
For $m = 5$, the targeted spectral range has $M = 41$, $\chi = 11.2\%$, and $G = 17$.
As in the Delaunay network, we average over $20$ independent simulated-annealing realizations for both $P_{\mathrm{targ}}(\lambda) = \lambda/\Lambda$ ($\alpha = 2$) and $P_{\mathrm{targ}}(\lambda) = (\lambda/\Lambda)^3$ ($\alpha = 6$), leaving modes above $\Lambda$ unconstrained.

Figure~\ref{fig:sierpinski_summary}(a) shows the ensemble-averaged normalized power spectra $P(\lambda)$ for both $m = 5$ and $m = 6$.
For $\alpha = 2$, both system sizes collapse tightly onto the linear target $\lambda/\Lambda$ down to their respective Fiedler eigenvalues; at $m = 6$, the spectrum tracks $\lambda/\Lambda$ across nearly three decades down to $\lambda_2 \approx 1.15 \times 10^{-3}$, achieving $P(\lambda_2) \approx 1.47 \times 10^{-3}$ (target $1.47 \times 10^{-3}$) and an eigenspace log--log slope of $0.998$.
For the $\alpha = 6$ target, the level-$5$ ensemble tracks $(\lambda/\Lambda)^3$ closely across its entire targeted band.
The level-$6$ ensemble extends the spectrum downward by a factor of $5$ in $\lambda_2$, attaining an overall log--log slope of $3.06$ and suppressing the lowest eigenspace by more than eight orders of magnitude relative to the random baseline ($P(\lambda_2) \approx 9.99 \times 10^{-9}$, versus the target $3.15 \times 10^{-9}$).

Unlike the smooth Delaunay spectrum, the level-$6$ $\alpha = 6$ power spectrum rises noticeably above the target $(\lambda/\Lambda)^3$ at intermediate eigenvalues ($\lambda \in [0.03, 0.7]$).
This deviation reflects the interplay between the fractal's spectral structure and the discrete binary field.
First, because $d_s < 2$ pushes $\lambda_2/\Lambda$ down to $\sim 1.5 \times 10^{-3}$ at $m = 6$, the cubic target spans nearly nine orders of magnitude across $(0, \Lambda)$---far wider than on either the Delaunay graph or the smaller $m = 5$ gasket---so the relative-error objective prioritizes locking in the lowest modes early during annealing.
Second, many mid-band eigenvalues of the Sierpi\'nski Laplacian are highly degenerate, with eigenvectors localized on individual sub-triangles.
Simultaneously suppressing all modes in a degenerate eigenspace requires balancing the discrete binary occupation within every sub-triangle at that scale.
Together, these factors limit how tightly a binary field can suppress mid-band degenerate clusters while maintaining eight-decade suppression at $\lambda_2$.

The resulting normalized excess spreadabilities $[\mathcal{S}(\infty) - \mathcal{S}(t)]/\phi_1 = \mathrm{Var}[c(t/2)]/(\phi_1\phi_2)$ are shown in Fig.~\ref{fig:sierpinski_summary}(b).
With $d_s \approx 1.365$, Eq.~\eqref{eq:graph_scaling} predicts pre-asymptotic power-law decays $\propto t^{-(d_s + \alpha)/2}$ prior to the finite-size crossover $t^* = 1/\lambda_2$: $t^{-0.683}$ for the random baseline ($\alpha = 0$), $t^{-1.683}$ for $\alpha = 2$, and $t^{-3.683}$ for $\alpha = 6$.
Comparing $m = 5$ (dashed) and $m = 6$ (solid) directly confirms the finite-size scaling of this regime: for all three ensembles, the two sizes collapse at short and intermediate times, after which the $m = 5$ curves peel off into finite-size exponential decay past $t_5^* \approx 174$, whereas the $m = 6$ curves continue along the predicted power laws out to $t_6^* \approx 866$---widening the pre-asymptotic window by a factor of $5$ in time.
Although the mid-band spectral excess in the $(m = 6$, $\alpha = 6)$ ensemble slightly delays the onset of its scaling regime relative to $m = 5$, late-time relaxation is governed by the strongly suppressed low-$\lambda$ tail, and the measured exponents over the level-$6$ pre-asymptotic window closely confirm all three predictions: $0.718$ (random), $1.690$ ($\alpha = 2$), and $3.717$ ($\alpha = 6$), accompanied by mild log-periodic undulations stemming from the discrete hierarchical spectrum.
Crucially, because the gasket is embedded in two dimensions ($d = 2$) yet relaxes with exponents governed by $d_s \approx 1.365$ rather than $d$, these curves directly verify that graph-hyperuniform diffusion is controlled by the spectral dimension rather than the embedding dimension.

Figure~\ref{fig:sierpinski_summary}(c) illustrates the corresponding direct-space homogenization for representative level-$6$ configurations at $t = 0$ (top row) and $t \approx 34.86$ (bottom row), the time at which the exact random baseline reaches $0.01$.
As in the Delaunay network, large-scale positive and negative concentration fluctuations $\mathbf{c}(t) - \phi_2 \mathbf{1}$ still span entire sub-triangles in the random configuration, whereas both the $\alpha = 2$ and $\alpha = 6$ fields have already relaxed almost uniformly to $\phi_2$, corresponding to concentration-variance reductions by factors of approximately $72$ and $4500$ relative to the random baseline, respectively.

\subsection{Critical Erd\H{o}s--R\'enyi percolation cluster}
\label{sec:results_er}

\begin{figure*}[htp]
    \centering
    \includegraphics[width=0.9\textwidth]{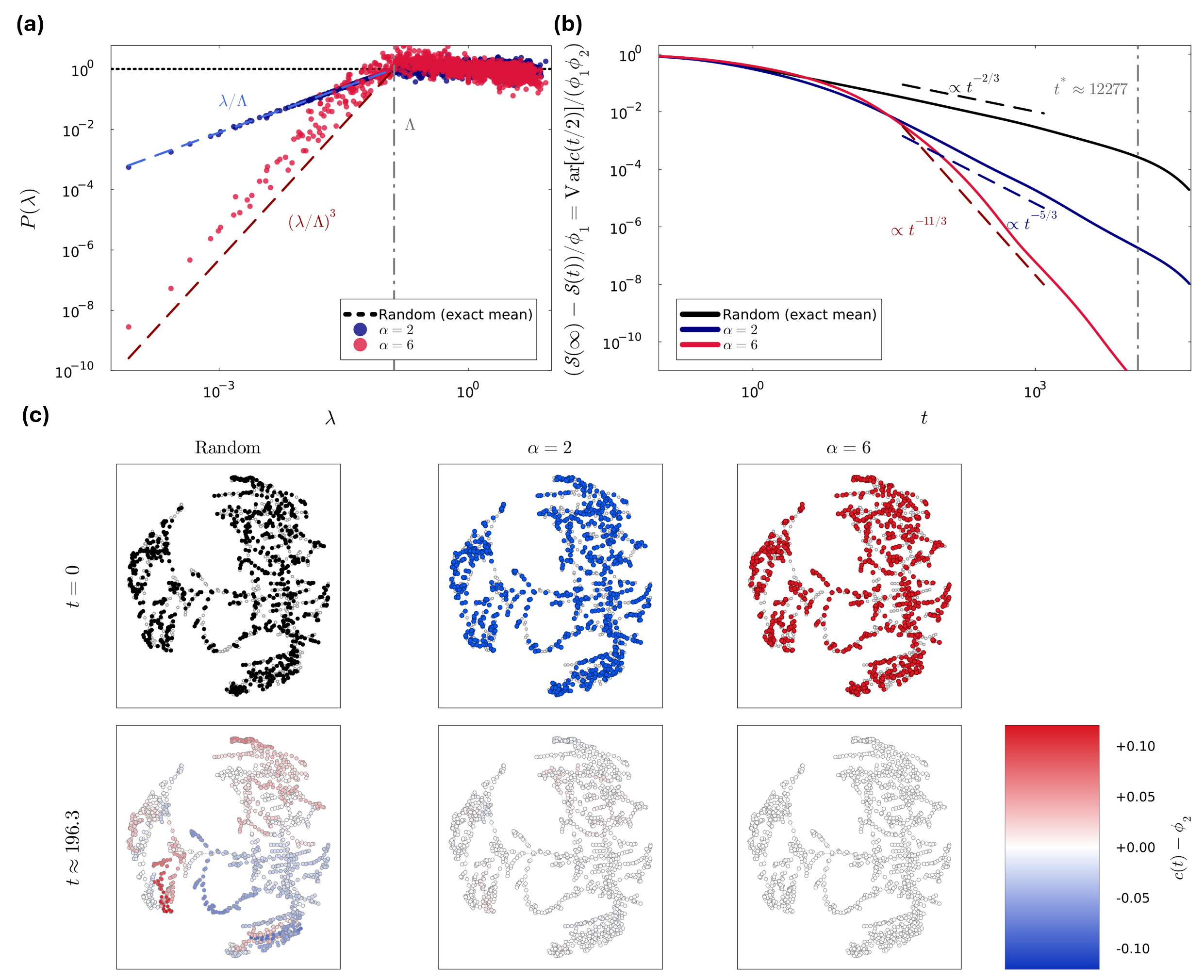}
    \caption{Spectral optimization and diffusive homogenization of binary node signals on the largest connected component of a critical Erd\H{o}s--R\'enyi graph ($N = 1556$, $E = 1555$, $N\phi_2 = 778$, $\phi_2 = 1/2$).
    (a)~Ensemble-averaged normalized graph Fourier power spectra $P(\lambda)$ over $20$ simulated-annealing realizations targeting $P_{\mathrm{targ}}(\lambda) = \lambda/\Lambda$ ($\alpha = 2$, blue) and $P_{\mathrm{targ}}(\lambda) = (\lambda/\Lambda)^3$ ($\alpha = 6$, red) over the $M = 156$ nonzero modes below the cutoff $\Lambda = 0.1278$ (vertical dash-dotted line).
    Dashed lines indicate the power-law targets, and the horizontal dotted line marks the exact mean power spectrum for a random occupation signal.
    (b)~Normalized excess spreadability $[\mathcal{S}(\infty) - \mathcal{S}(t)]/\phi_1 = \mathrm{Var}[c(t/2)]/(\phi_1\phi_2)$ for the exact random mean (black), $\alpha = 2$ (blue), and $\alpha = 6$ (red). Dashed guide lines show the predicted pre-asymptotic power laws $t^{-2/3}$, $t^{-5/3}$, and $t^{-11/3}$ set by $d_s = 4/3$ prior to the finite-size crossover $t^* \approx 12{,}277$ (vertical dash-dotted line).
    (c)~Representative configurations displayed on a fixed 2D projection of a force-directed spring layout (for topological visualization only) at $t = 0$ (top row; filled markers denote occupied nodes) and centered diffused fields $c(t) - \phi_2$ at $t \approx 196.3$ (bottom row, shared color scale) for the random, $\alpha = 2$, and $\alpha = 6$ signals.}
    \label{fig:er_summary}
\end{figure*}

Finally, we apply the same spectral optimization pipeline to the largest connected component of a critical Erd\H{o}s--R\'enyi random graph ($N = 1556$, $E = 1555$, forming a tree), which possesses no natural Euclidean embedding, has spectral dimension $d_s = 4/3 \approx 1.333$, and exhibits a finite-size diffusion time $t^* = 1/\lambda_2 \approx 12{,}277$.
Fixing the number of occupied vertices at $N\phi_2 = 778$ ($\phi_2 = 1/2$), we target the $M = 156$ nonzero eigenmodes ($10.0\%$ of the spectrum) below the cutoff $\Lambda = 0.1278$ (placed midway between $\lambda_{157} = 0.12775$ and $\lambda_{158} = 0.12790$) and average over $20$ independent simulated-annealing realizations for both $P_{\mathrm{targ}}(\lambda) = \lambda/\Lambda$ ($\alpha = 2$) and $P_{\mathrm{targ}}(\lambda) = (\lambda/\Lambda)^3$ ($\alpha = 6$), leaving modes above $\Lambda$ unconstrained.

Figure~\ref{fig:er_summary}(a) shows the ensemble-averaged normalized power spectra $P(\lambda)$.
Over more than three decades in $\lambda$ down to the Fiedler eigenvalue $\lambda_2 \approx 8.15 \times 10^{-5}$, the $\alpha = 2$ ensemble (blue) tracks the linear target with high fidelity, achieving a relative RMSE of $0.037$, a log--log slope of $1.012$, and $P(\lambda_2) \approx 5.54 \times 10^{-4}$ (target $6.37 \times 10^{-4}$).
For the $\alpha = 6$ target (red), the optimization suppresses the lowest mode by more than eight and a half orders of magnitude relative to the random baseline ($P(\lambda_2) \approx 2.81 \times 10^{-9}$, versus the target $2.59 \times 10^{-10}$) and yields a log--log slope of $2.63$.
As in the Sierpi\'nski gasket, the nearly ten-decade dynamic range of $(\lambda/\Lambda)^3$ across $(0, \Lambda)$ causes the lowest modes to dominate the relative-error objective, leaving a moderate excess above the cubic target at intermediate eigenvalues; above $\Lambda$, both ensembles return to the uncorrelated baseline $P \approx 1$.

The resulting normalized excess spreadabilities $[\mathcal{S}(\infty) - \mathcal{S}(t)]/\phi_1 = \mathrm{Var}[c(t/2)]/(\phi_1\phi_2)$ are shown in Fig.~\ref{fig:er_summary}(b).
With $d_s = 4/3$, Eq.~\eqref{eq:graph_scaling} predicts pre-asymptotic power-law decays $t^{-2/3} \approx t^{-0.667}$ (random), $t^{-5/3} \approx t^{-1.667}$ ($\alpha = 2$), and $t^{-11/3} \approx t^{-3.667}$ ($\alpha = 6$) prior to $t^* \approx 12{,}277$.
Over the baseline scaling window $[5/\Lambda,\, t^*/10] \approx [39.1, 1228]$, we measure exponents of $0.730$, $1.682$, and $3.501$, in close agreement with all three predictions.
Notably, although the critical Erd\H{o}s--R\'enyi cluster has nearly the same spectral dimension as the Sierpi\'nski gasket ($d_s = 4/3 \approx 1.333$ vs.\ $1.365$), its spreadability curves are visibly smoother and free of the log-periodic undulations seen in Fig.~\ref{fig:sierpinski_summary}(b), because the disordered tree spectrum is non-degenerate ($156$ distinct eigenvalues in $(0, \Lambda)$) and lacks the wide, hierarchical spectral gaps of the deterministic fractal.

Figure~\ref{fig:er_summary}(c) visualizes the corresponding homogenization on a fixed force-directed layout at $t = 0$ (top row) and $t \approx 196.3$ (bottom row), the time at which the exact random-reference excess spreadability reaches $0.01$.
At $t \approx 196.3$, prominent positive and negative concentration deviations $\mathbf{c}(t) - \phi_2 \mathbf{1}$ still persist across major branches of the tree under random occupation, whereas both the $\alpha = 2$ and $\alpha = 6$ fields have already relaxed almost uniformly to $\phi_2$: the ensemble excess spreadability drops from $10^{-2}$ to $2.78 \times 10^{-4}$ ($\alpha = 2$) and $3.25 \times 10^{-5}$ ($\alpha = 6$), while the spatial concentration variance $\mathrm{Var}[c(t)]$ (which corresponds to the excess spreadability at $2t \approx 392.6$) is reduced relative to random occupation by factors of approximately $71$ and $2700$, respectively.

\subsection{Effective resistance and direct-space pair correlations}
\label{sec:results_resistance}

\begin{table*}[htp]
\caption{Ensemble-averaged time-integrated excess spreadability $\tau_S$ (effective-resistance energy distance) and suppression ratios $\tau_S / \mathbb{E}_{\mathrm{rand}}[\tau_S]$ against the exact uniformly random baseline $\mathbb{E}_{\mathrm{rand}}[\tau_S]$ [Eq.~\eqref{eq:tau_s_rand}] across the three non-lattice graph models including two sizes of the Sierpi\'nski gasket ($\phi_2 \approx 1/2$, mean $\pm$ standard error over $20$ simulated-annealing realizations).}
\label{tab:tau_s}
\begin{ruledtabular}
\begin{tabular}{lcccccc}
Graph model & $d_s$ & $\mathbb{E}_{\mathrm{rand}}[\tau_S]$ & $\tau_S$ & $\tau_S / \mathbb{E}_{\mathrm{rand}}[\tau_S]$ & $\tau_S$ & $\tau_S / \mathbb{E}_{\mathrm{rand}}[\tau_S]$ \\
 & & (Random) & ($\alpha = 2$) & ($\alpha = 2$) & ($\alpha = 6$) & ($\alpha = 6$) \\
\hline
Delaunay ($N = 2000$) & $2$ & $0.3900$ & $0.2226 \pm 0.0006$ & $0.5709 \pm 0.0015$ & $0.1936 \pm 0.0005$ & $0.4964 \pm 0.0014$ \\
Sierpi\'nski ($m = 5$, $N = 366$) & $1.365$ & $1.9795$ & $0.4246 \pm 0.0033$ & $0.2145 \pm 0.0017$ & $0.3596 \pm 0.0061$ & $0.1817 \pm 0.0031$ \\
Sierpi\'nski ($m = 6$, $N = 1095$) & $1.365$ & $3.3076$ & $0.4247 \pm 0.0026$ & $0.1284 \pm 0.0008$ & $0.4322 \pm 0.0050$ & $0.1307 \pm 0.0015$ \\
Critical ER ($N = 1556$) & $4/3$ & $20.943$ & $1.920 \pm 0.013$ & $0.0917 \pm 0.0006$ & $2.243 \pm 0.050$ & $0.1071 \pm 0.0024$ \\
\end{tabular}
\end{ruledtabular}
\end{table*}

To test the effective-resistance interpretation of Sec.~\ref{sec:dir_resistance} quantitatively, we evaluate the time-integrated excess spreadability $\tau_S$ [Eq.~\eqref{eq:tau_s_spectral}] across our three non-lattice host networks: the $N = 2000$ periodic Delaunay triangulation, the Sierpi\'nski gasket at levels $m = 5$ ($N = 366$) and $m = 6$ ($N = 1095$), and the critical Erd\H{o}s--R\'enyi percolation cluster ($N = 1556$).
For each graph, we compare the ensemble-averaged $\tau_S$ of the $\alpha = 2$ and $\alpha = 6$ hyperuniform ensembles against the exact random-signal baseline $\mathbb{E}_{\mathrm{rand}}[\tau_S]$ [Eq.~\eqref{eq:tau_s_rand}].

Table~\ref{tab:tau_s} summarizes the measured $\tau_S$ values and dimensionless suppression ratios $\tau_S / \mathbb{E}_{\mathrm{rand}}[\tau_S]$.
On the two-dimensional Delaunay network ($d_s = 2$), where $\mathbb{E}_{\mathrm{rand}}[\tau_S]$ grows only logarithmically with system size ($\sim \ln N$), spectral hyperuniformity reduces $\tau_S$ by roughly a factor of two for both $\alpha = 2$ and $\alpha = 6$.
The suppression is far more dramatic on the strongly recurrent networks ($d_s < 2$).
Because the mean pairwise resistance $\bar{R}_{\mathrm{all}}$ diverges algebraically as $N^{(2-d_s)/d_s}$ for $d_s < 2$ (scaling as $N^{0.465}$ on the Sierpi\'nski gasket and $N^{1/2}$ on the critical Erd\H{o}s--R\'enyi cluster), random occupation incurs a large global equilibration time $\mathbb{E}_{\mathrm{rand}}[\tau_S]$ \eqref{eq:tau_s_rand}.
In contrast, both the $\alpha = 2$ and $\alpha = 6$ targets satisfy $\alpha > 2 - d_s$, suppressing the diverging low-$\lambda$ tail and collapsing $\tau_S$ to an $\mathcal{O}(1)$ timescale.
Comparing levels $m = 5$ and $m = 6$ of the Sierpi\'nski gasket confirms this scaling directly: as $N$ triples, $\mathbb{E}_{\mathrm{rand}}[\tau_S]$ increases by a factor of $1.67$ (matching the exact fractal scaling $5/3$), whereas $\tau_S$ for $\alpha = 2$ remains essentially invariant, driving the suppression ratio $\tau_S / \mathbb{E}_{\mathrm{rand}}[\tau_S]$ down from $0.215$ to $0.128$.
For $\alpha = 6$, $\tau_S$ increases by a factor of 1.20 from $m = 5$ to $m = 6$, which reflects imperfect optimization of the steeper cubic target at $m = 6$: because $\lambda_2$ at $m = 6$ is five times smaller than at $m = 5$, the target $(\lambda/\Lambda)^3$ spans nearly nine decades, leaving a mid-band spectral excess below $\Lambda$ [Fig.~\ref{fig:sierpinski_summary}(a)] that contributes directly to $\tau_S = N^{-1}\sum_{i=2}^{N} P(\lambda_i)/\lambda_i$.
Even with this mid-band excess, $\tau_S$ remains $\mathcal{O}(1)$ and the suppression ratio still falls from $0.182$ to $0.131$.
On the critical Erd\H{o}s--R\'enyi cluster, $\tau_S / \mathbb{E}_{\mathrm{rand}}[\tau_S]$ drops even further to $0.092$ ($\alpha = 2$) and $0.107$ ($\alpha = 6$)---demonstrating directly that graph-hyperuniform placement cancels global resistive bottlenecks without modifying a single edge.

Notably, increasing the hyperuniformity exponent from $\alpha = 2$ to $\alpha = 6$ yields only a modest further reduction in $\tau_S$ on the Delaunay network ($0.2226$ to $0.1936$) and the level-$5$ Sierpi\'nski gasket ($0.4246$ to $0.3596$), and a slight increase on the level-$6$ Sierpi\'nski gasket ($0.4247$ to $0.4322$) and critical Erd\H{o}s--R\'enyi cluster ($1.920$ to $2.243$).
This saturation occurs because once $\alpha > 2 - d_s$, the small-$\lambda$ divergence in $\tau_S = N^{-1}\sum_{i=2}^{N} P(\lambda_i)/\lambda_i$ is already eliminated, leaving the integrated spreadability dominated by modes near and above the optimization cutoff $\Lambda$ rather than by the long-time (small-$\lambda$) behavior.
Moreover, because the total spectral weight is strictly conserved by Parseval's identity ($\sum_{i=2}^{N} P(\lambda_i) = N$), stronger suppression across $(0, \Lambda)$ pushes additional spectral weight into the unconstrained modes immediately above $\Lambda$, while the wider dynamic range at large $\alpha$ and small $\lambda_2$ makes mid-band suppression harder to achieve in discrete binary optimization.
Consequently, increasing $\alpha$ beyond $2 - d_s$ does not reliably decrease $\tau_S$ further; reducing the global equilibration time further requires extending the optimization cutoff $\Lambda$ to higher eigenvalues.

\begin{figure*}[htp]
    \centering
    \includegraphics[width=0.7\textwidth]{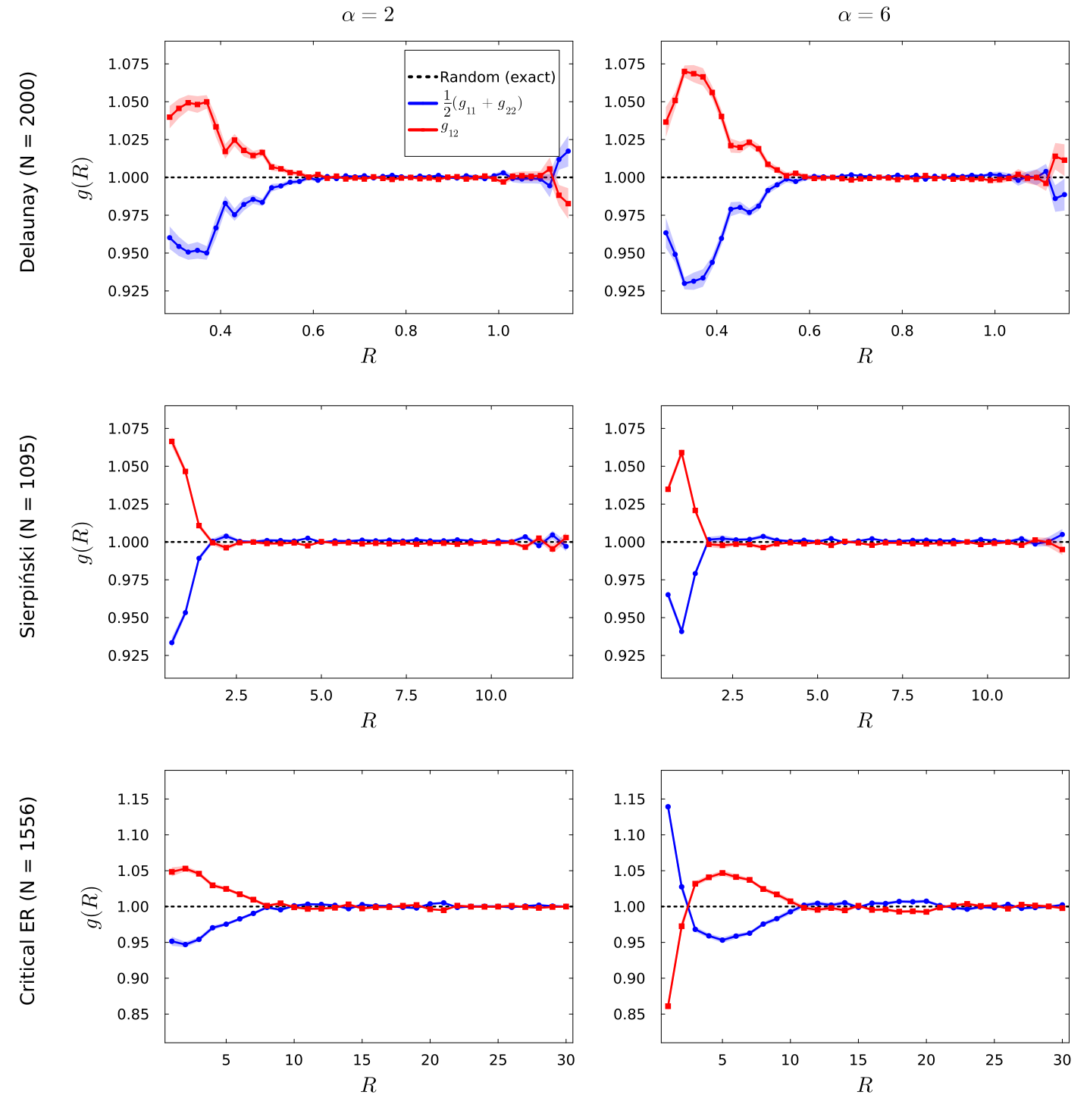}
    \caption{Resistance-space pair correlation functions $\frac{1}{2}[g_{11}(R) + g_{22}(R)]$ (blue) and $g_{12}(R)$ (red) for the periodic Delaunay triangulation ($N = 2000$, top), level-$6$ Sierpi\'nski gasket ($N = 1095$, middle), and critical Erd\H{o}s--R\'enyi cluster ($N = 1556$, bottom) at $\alpha = 2$ (left) and $\alpha = 6$ (right). Curves show ensemble means and shaded standard errors over $20$ realizations ($\phi_2 \approx 1/2$); dashed lines mark the exact random baseline $g(R) = 1$. On the critical Erd\H{o}s--R\'enyi tree, $R$ coincides identically with the integer shortest-path distance.}
    \label{fig:resistance_g_all}
\end{figure*}

To study how the resistance-space energy distance~\eqref{eq:tau_s_energy_dist} manifests in direct space, we compute the resistance-space pair correlation functions $g_{ab}(R)$ ($a, b \in \{1, 2\}$) across all three non-lattice host networks:
\begin{equation}
    g_{ab}(R) \equiv \frac{\mathcal{N}_{ab}(R) / M_{ab}}{\mathcal{N}_{\mathrm{all}}(R) / M_{\mathrm{all}}},
    \label{eq:gab_def}
\end{equation}
where $\mathcal{N}_{ab}(R)$ and $\mathcal{N}_{\mathrm{all}}(R)$ are the numbers of unordered distinct vertex pairs with effective resistance $R_{ij}$ in bin $R$ belonging to phases $(a, b)$ and to the full graph, respectively, normalized by the corresponding total pair counts $M_{aa} = N_a(N_a - 1)/2$, $M_{12} = N_1 N_2$, and $M_{\mathrm{all}} = N(N - 1)/2$.
By construction, uniformly random occupation yields $\mathbb{E}_{\mathrm{rand}}[g_{ab}(R)] = 1$ at every $R$.

Figure~\ref{fig:resistance_g_all} displays the average intra-phase correlation $\frac{1}{2}[g_{11}(R) + g_{22}(R)]$ alongside the inter-phase correlation $g_{12}(R)$ for both $\alpha = 2$ and $\alpha = 6$ hyperuniform signals on the three non-lattice graphs studied in this work.
For $\alpha = 2$, all three graphs exhibit a clean small-$R$ correlation hole in the intra-phase distribution ($\frac{1}{2}[g_{11}(R) + g_{22}(R)] \approx 0.93\text{--}0.95$), mirrored by an excess of unlike-phase pairs ($g_{12} > 1$), before relaxing monotonically to unity.
In terms of Eq.~\eqref{eq:tau_s_energy_dist}, this short-resistance repulsion between like vertices raises $\bar{R}_{11}$ and $\bar{R}_{22}$ while lowering $\bar{R}_{12}$, directly accounting for the suppression of $\tau_S$ in Table~\ref{tab:tau_s}.

At $\alpha = 6$, the three networks reveal a systematic crossover governed by the dimensionless cutoff ratio $\Lambda / \bar{\lambda}$, where $\bar{\lambda} = 2E/(N-1) = 2/\bar{R}_{\mathrm{edge}}$ is the mean nonzero Laplacian eigenvalue and $\bar{R}_{\mathrm{edge}} = (N-1)/E$ is the exact mean nearest-neighbor (edge) effective resistance by Foster's theorem.
(In the limit $N \to \infty$, $\bar{\lambda}$ approaches the mean coordination number $\bar{z}$.)
On the Delaunay network ($\Lambda/\bar{\lambda} \approx 0.31$), the cutoff scale $1/\Lambda$ lies close to $\bar{R}_{\mathrm{edge}}$, so the small-$R$ hole simply deepens ($\approx 0.95 \to 0.93$).
On the Sierpi\'nski gasket ($\Lambda/\bar{\lambda} \approx 0.20$), the innermost bin begins to lift back toward unity as the trough shifts outward to $R \approx 1.05$.
Finally, on the critical Erd\H{o}s--R\'enyi tree ($\Lambda/\bar{\lambda} \approx 0.064$), spectral weight expelled from $(0, \Lambda)$ piles up just above $\Lambda$, producing short-range \emph{clustering} of like vertices at $R = 1, 2$ followed by an intermediate-range correlation hole centered at $R = 5$ and a weak secondary oscillation near $R \approx 19$.
This short-range clustering directly accounts for the slight increase in $\tau_S$ from $\alpha = 2$ to $\alpha = 6$ on the Erd\H{o}s--R\'enyi cluster in Table~\ref{tab:tau_s}, and underscores that spectral hyperuniformity is intrinsically a long-wavelength property that does not require nearest-neighbor repulsion.

\section{Discussion and Conclusions}
\label{sec:conclusions}

In this work, we have formulated a diffusion-spreadability framework for characterizing and constructing spectrally hyperuniform binary node signals on undirected, connected graphs. By expressing the normalized excess spreadability $[\mathcal{S}(\infty) - \mathcal{S}(t)]/\phi_1$ in the eigenbasis of the combinatorial graph Laplacian $L$, we established a discrete graph analogue of the continuum spreadability--structure relation~\eqref{continuum_pragertorquato} in which the normalized graph Fourier power spectrum $P(\lambda)$ plays the role of the continuum spectral density. In the large-graph limit, power-law suppression $P(\lambda) \sim \lambda^{\alpha/2}$ ($\alpha > 0$) as $\lambda \to 0$ accelerates pre-asymptotic relaxation from the uncorrelated baseline $t^{-d_s/2}$ to $t^{-(d_s + \alpha)/2}$, where $d_s$ is the intrinsic spectral dimension of the host graph. Alongside this spectral definition, we derived two exact direct-space interpretations: the heat kernel $K(t) = e^{-tL}$ defines topology-adapted diffusive windows of effective volume $V_{\mathrm{eff}}(t) = N/\mathrm{Tr}(e^{-2tL}) \sim t^{d_s/2}$ within which hyperuniform signals suppress concentration variance faster than $1/V_{\mathrm{eff}}(t)$, while the time-integrated excess spreadability $\tau_S$ is proportional to the statistical energy distance between occupied and unoccupied nodes in effective-resistance space, or equivalently, the Joule power dissipated by a neutral binary current distribution on the resistor network.

Our numerical study focused on four idealized synthetic graph families that demonstrate key fundamental aspects of graph-spectral hyperuniformity.
The square lattice verifies exact convergence to continuum Euclidean spreadability as the mesh size decreases to zero.
The Poisson-induced Delaunay network ($d_s = 2$) distinguishes topological disorder from Euclidean geometry: suppressing low-lying Laplacian modes drives the Euclidean structure factor of the occupied vertices to $S_{\mathrm{occ}}(k) \to \phi_2 S_{\mathrm{host}}(k) \approx \phi_2$ rather than zero, proving that Euclidean hyperuniformity on an embedded spatial network generally requires \emph{both} a Euclidean-hyperuniform host and a graph-hyperuniform node signal.
Finally, the Sierpi\'nski gasket ($d_s \approx 1.365$) and the critical Erd\H{o}s--R\'enyi tree ($d_s = 4/3$) decouple the spectral dimension $d_s$ from the embedding dimension $d$---and, in the Erd\H{o}s--R\'enyi case, dispense with Euclidean-space embedding altogether---confirming that relaxation is governed universally by $d_s$ while exposing how fractal degeneracies and wide spectral dynamic ranges constrain discrete binary optimization at large $\alpha$.

From a broader theoretical standpoint, this framework extends the reach of hyperuniformity theory to general undirected connected networks with a finite spectral dimension.
Traditionally, hyperuniformity has been defined through the suppression of density fluctuations inside geometric spheres of radius $R$ or the vanishing of a Euclidean structure factor as $|\mathbf{k}| \to 0$. 
Yet a vast class of physical, biological, and technological systems operates on relational or constrained topologies---porous media, vascular meshes, power grids, and communication fabrics---where transport is dictated by network connectivity rather than geometric distance. 
By grounding hyperuniformity in diffusion spreadability and effective resistance, our results show that large-scale uniformity on a network is fundamentally a \emph{dynamical and topological} property: a binary node signal is graph-spectral hyperuniform precisely when occupied and unoccupied nodes are interleaved across every low-conductance cut and bottleneck, preventing slow, system-spanning modes from being excited.

Equally important is the practical principle that emerges from our results: \emph{substantial transport control without rewiring}.
In real infrastructure and engineered systems, modifying the underlying network topology---such as adding high-voltage transmission lines, laying new fiber-optic trunks, or altering a pore network---is often prohibitively expensive or physically impossible.
Our results demonstrate that on a fixed graph, simply rearranging which nodes hold the initial binary state can suppress long-time concentration variances by two to four orders of magnitude and substantially decrease global equilibration times without changing a single edge.
Because the time-integrated spreadability $\tau_S$ is literally the resistive Joule dissipation of a neutral current distribution, graph-spectrally hyperuniform placement provides a direct, physically interpretable criterion for \emph{load balancing and damage control}---for instance, siting distributed energy storage, backup generators, or computational workloads across irregular power or communication networks so that supply and demand cancel locally across weak inter-regional corridors rather than driving slow, lossy global flows.

A similar topological logic extends to cybersecurity, computer virus prevention, and containment on irregular networks. 
When defensive resources, security patches, or monitoring nodes are distributed randomly or clustered in one region of a communication or server network, large weakly connected subgraphs remain predominantly unprotected, creating macroscopic pockets where malware, misinformation, or cascading faults can propagate before reaching a defended node. 
Framing the defended and undefended sites as a binary signal on the network, suppressing the low-eigenvalue Laplacian modes mitigates these large-scale vulnerable imbalances across every topological bottleneck simultaneously. 
More generally, any resource-allocation problem on a fixed network in which a conserved quantity must rapidly equilibrate stands to benefit from graph-hyperuniform design.

Finally, establishing these exact scaling laws on canonical graphs sets the stage for several concrete extensions toward large-scale empirical applications.
First, although we focused here on binary node signals and symmetric unit-weight edges, the spreadability formalism is readily extendable to nonbinary node signals as well as to general edge diffusion rules, such as weighted, directed, or nonreciprocal exchange networks governed by general rate matrices or directed graph Laplacians.
Second, because our simulated-annealing algorithm relies on explicit low-lying Laplacian eigenvectors, developing scalable direct-space heuristics---such as greedy effective-resistance energy-distance minimization or multilevel spectral coarsening---will be essential for constructing hyperuniform node signals on real-world networks with $N \gtrsim 10^5$ nodes.
Geodesic blue-noise sampling heuristics such as the void-and-cluster algorithm~\cite{parada2019blue} already offer vertex-domain constructions without explicit spectral decomposition.
Our work suggests that it is worth studying whether effective-resistance heuristics can be better aligned with diffusive transport on bottlenecked networks where shortest-path distances do not capture parallel pathways.
Third, extending these ideas to temporal networks and nonlinear spreading dynamics will broaden their reach to more realistic transport processes.
Together, these theoretical foundations and algorithmic directions position graph-spectral hyperuniformity as a versatile bridge between disordered-systems physics and network science.

\section{Acknowledgments}
H. W. thanks Andrea J. Liu, John C. Crocker, Yoichiro Mori, Yang Jiao, and Charles E. Maher for fruitful discussions and is grateful for the support from the University of Pennsylvania Soft and Living Matter Postdoctoral Fellowship and the hospitality of the Princeton Center for Theoretical Sciences.
S. T. acknowledges the support of the Army Research Office through the 
MURI program under grant number W911NF-22-2-0103. 

\appendix

\section{Simulated Annealing Optimization Protocol}
\label{app:sa_protocol}
\begin{table*}[htp]
\caption{Simulated annealing parameters for all eight hyperuniform ensembles ($20$ independent realizations each). Every run uses geometric cooling $T_{n+1} = \eta T_n$ with $\eta = 0.995$, $T_{\mathrm{final}} = 10^{-6}$, and $n_{\mathrm{sweeps}} = 100$ sweeps ($100N$ swap proposals) per temperature step, followed by a deterministic greedy $1$-swap polish.}
\label{tab:sa_params}
\begin{ruledtabular}
\begin{tabular}{lccccccc}
Graph model & $N$ & $B$ & $M$ & $\Lambda$ & $\alpha$ & $T_{\mathrm{initial}}$ & Proposals / temp \\
\hline
Delaunay & $2000$ & $1000$ & $200$ & $1.866$ & $2$ & $1.0$ & $2.00 \times 10^5$ \\
Delaunay & $2000$ & $1000$ & $200$ & $1.866$ & $6$ & $10^{2}$ & $2.00 \times 10^5$ \\
Sierpi\'nski ($m = 5$) & $366$ & $183$ & $41$ & $0.787$ & $2$ & $10$ & $3.66 \times 10^4$ \\
Sierpi\'nski ($m = 5$) & $366$ & $183$ & $41$ & $0.787$ & $6$ & $10^{8}$ & $3.66 \times 10^4$ \\
Sierpi\'nski ($m = 6$) & $1095$ & $547$ & $122$ & $0.787$ & $2$ & $10$ & $1.095 \times 10^5$ \\
Sierpi\'nski ($m = 6$) & $1095$ & $547$ & $122$ & $0.787$ & $6$ & $10^{8}$ & $1.095 \times 10^5$ \\
Critical ER & $1556$ & $778$ & $156$ & $0.128$ & $2$ & $10$ & $1.556 \times 10^5$ \\
Critical ER & $1556$ & $778$ & $156$ & $0.128$ & $6$ & $10^{10}$ & $1.556 \times 10^5$ \\
\end{tabular}
\end{ruledtabular}
\end{table*}

To construct binary graph signals $\mathbf{c} \in \{0,1\}^N$ with prescribed low-frequency power spectra at fixed filling fraction $\phi_2  \approx 1/2$, we optimize $\mathbf{c}$ directly in the Laplacian eigenbasis using simulated annealing (SA) followed by a deterministic greedy quench.

For each graph model and exponent $\alpha \in \{2, 6\}$, we generate $20$ independent realizations initialized from uniformly random binary configurations with fixed occupation number. 
At each Monte Carlo proposal, one occupied vertex $j \in V_2$ ($c_j = 1$) and one unoccupied vertex $k \in V_1$ ($c_k = 0$) are selected uniformly at random and proposed for exchange. 
This move strictly conserves $\phi_2$ and allows the $M$ targeted eigenmode projections $\tilde{c}_m = \mathbf{u}_m\cdot\mathbf{c}$ to be updated in $\mathcal{O}(M)$ operations via $\tilde{c}_m' = \tilde{c}_m + u_{mk} - u_{mj}$.

Proposals are accepted according to the Metropolis criterion.
All ensembles use a geometric cooling schedule $T_{n+1} = \gamma T_n$ with cooling factor $\gamma = 0.995$, final temperature $T_{\mathrm{final}} = 10^{-6}$, and $n_{\mathrm{sweeps}} = 100$ sweeps ($100 N$ swap proposals) per temperature step. 
The initial temperature $T_{\mathrm{initial}}$ is chosen to match the initial energy scale of the corresponding target and weighting; see SA parameters in Table \ref{tab:sa_params}.
Annealing terminates early upon freeze-out if $30$ consecutive temperature steps record zero accepted swaps once $T < 10^{-4}$ ($T < 10^{-3}$ for Delaunay $\alpha = 2$). Finally, each annealed configuration undergoes a deterministic greedy $1$-swap descent that iteratively applies the steepest-descent occupied--unoccupied exchange until no single swap lowers $\mathcal{E}(\mathbf{c})$ by more than $10^{-12}$.

\section{Extraction of spectral and spreadability exponents}
\label{app:fitting}

To quantify the small-$\lambda$ scaling of the ensemble-averaged normalized power spectrum $P(\lambda)$, we first group degenerate Laplacian eigenvalues into distinct eigenspaces $\{g_k\}$ with mean eigenvalue $\bar{\lambda}_k$ and basis-invariant eigenspace-averaged power $\bar{P}_k$ as in Eq. (\ref{eq:methods_cost}).
Over all $G$ distinct eigenspaces in the targeted range $(0, \Lambda)$, we perform an ordinary least-squares linear fit in log--log coordinates,
\begin{equation}
    \ln \bar{P}_k = a + \frac{\alpha_{\mathrm{eff}}}{2} \ln \bar{\lambda}_k,
    \label{eq:methods_spec_fit}
\end{equation}
to extract the empirical low-frequency slope $\alpha_{\mathrm{eff}}/2$.

To extract the pre-asymptotic power-law decay exponent $\beta$ of the normalized excess spreadability $\tilde{\mathcal{S}}(t) \equiv [\mathcal{S}(\infty) - \mathcal{S}(t)]/\phi_1$, we evaluate $\tilde{\mathcal{S}}(t)$ on a logarithmically spaced time grid and fit $\ln \tilde{\mathcal{S}}(t) = b - \beta \ln t$ by ordinary least squares over an intermediate scaling window $t_{\min} \le t \le t_{\max}$.
Using logarithmically spaced sample times weights each decade in $t$ uniformly.
Because the power-law regime is bounded below by the cutoff timescale $\Lambda^{-1}$ and above by the finite-size diffusion time $t^* = 1/\lambda_2$ (beyond which $\tilde{\mathcal{S}}(t)$ crosses over to exponential decay $\propto e^{-\lambda_2 t}$), we set $t_{\min}$ as a multiple of $\Lambda^{-1}$ and $t_{\max}$ as a fixed fraction of $t^*$.

When the scale separation $\Lambda / \lambda_2 = \Lambda t^*$ is wide, we use $[t_{\min}, t_{\max}] = [5/\Lambda,\, t^*/10]$.
For the critical Erd\H{o}s--R\'enyi cluster, where $\Lambda t^* \approx 1.57 \times 10^3$, this gives $[t_{\min}, t_{\max}] = [39.1, 1228]$.
For the Sierpi\'nski gasket ($\Lambda t^* \approx 682$), we use $t_{\max} = 120 \approx 0.14\,t^*$ with $t_{\min} = 6 \approx 4.7/\Lambda$ (random), $8 \approx 6.3/\Lambda$ ($\alpha = 2$), and $10 \approx 7.9/\Lambda$ ($\alpha = 6$), shifting $t_{\min}$ slightly upward with $\alpha$ because steeper low-$\lambda$ suppression requires longer times for the unconstrained $\lambda > \Lambda$ tail to fall below the targeted band.
For the periodic Delaunay network, where the spectral ratio $\Lambda t^* \approx 54$ is narrower, $[5/\Lambda,\, t^*/10]$ does not span a full decade; we therefore widen the window to $t \in [1.5, 15]$ (random), $[2.0, 16]$ ($\alpha = 2$), and $[3.5, 18]$ ($\alpha = 6$), corresponding to $t_{\min} \approx (2.8\text{--}6.5)/\Lambda$ and $t_{\max} \approx (0.52\text{--}0.62)\,t^*$.
The resulting exponent $\beta$ is compared directly with the theoretical prediction $(d_s + \alpha)/2$.

\end{document}